\documentclass[11pt,a4paper]{article}
\usepackage[T1]{fontenc}
\usepackage{lmodern}
\usepackage{microtype}
\usepackage[margin=26mm]{geometry}
\usepackage{amsmath,amssymb,amsthm}
\usepackage{booktabs,array}
\usepackage[hidelinks]{hyperref}

\newtheorem{theorem}{Theorem}[section]
\newtheorem{lemma}[theorem]{Lemma}

\newtheorem{corollary}[theorem]{Corollary}
\theoremstyle{remark}

\newcommand{\ALG}{\operatorname{ALG}}
\newcommand{\OPT}{\operatorname{OPT}}

\title{Algorithms and Lower Bounds for\\Online Demand Strip Packing}
\author{\begin{tabular}{@{}c@{\qquad}c@{}}
  Paul Hesse\({}^{1}\) & Klaus Jansen\({}^{2}\) \\
  Rob van Stee\({}^{1}\) & Corinna Wambsganz\({}^{2}\)
  \end{tabular}\\[0.6em]
  {\small \({}^{1}\)University of Siegen, Germany}\\
  {\small \({}^{2}\)University of Kiel, Germany}}
\date{}
\hypersetup{
  pdftitle={Algorithms and Lower Bounds for Online Demand Strip Packing},
  pdfauthor={Paul Hesse, Klaus Jansen, Rob van Stee, Corinna Wambsganz}}
\begin{document}
\maketitle

\begin{abstract}
	In online demand strip packing, each arriving job has a duration and a
	positive demand and must immediately receive an irrevocable interval
	within a common time horizon. The objective is to minimize peak demand.
	We analyze alternating First Fit with geometric demand classes and
	obtain an absolute competitive ratio of \(11/3\), which is tight for
	this algorithm. A random shift and reflection, with wider demand classes, give expected
	ratio below \(3.182275\) against an oblivious adversary.
	Writing \(h_{\max}\) for the largest individual demand, we give a single
	deterministic online algorithm for arbitrary positive demands with
	peak at most \(\frac32\OPT+O(\sqrt{h_{\max}\OPT})\). It requires
	neither an accuracy parameter nor advance bounds on the optimum or
	the demands. Thus one algorithm attains asymptotic ratio \(3/2\),
	strengthening the earlier parameterized \(3/2+\varepsilon\) guarantee.
	For demands at most one, the bounded-demand version achieves
	\(\frac32\OPT+\frac{16}{5}\sqrt{1+\OPT}+24\), and a randomized profile
	algorithm attains asymptotic ratio \(1.469308\).
	On the lower-bound side, an adaptive marker construction gives a
	deterministic asymptotic lower bound of \(4/3\) with a proof that can
	be checked by hand. This bound already holds for unit demands. A fixed
	input family gives a randomized asymptotic lower bound above
	\(1.315072\), also for unit demands.
	The randomized bounds use exact finite certificates documented in a
	separate computational supplement.
\end{abstract}

\section{Introduction}
\label{sec:introduction}

A common scheduling task is to place jobs within a prescribed time
window while keeping the largest simultaneous demand small. Examples
include appointments that use divisible capacity and activities that
consume power. In the online setting, each placement must be chosen
before later jobs are known. A low average demand does not by itself
ensure a low peak: intervals of different durations may be forced to
overlap, and earlier placements cannot be moved.

Demand strip packing captures this difficulty without requiring each
job to occupy a fixed vertical position. The resulting flexibility
connects the problem to appointment scheduling, bin packing, and
makespan minimization, but does not make these online problems
equivalent. We study both absolute guarantees, which apply at every
scale, and asymptotic guarantees, which describe large instances
relative to the demand of an individual job.

\subsection{Model and performance measures}

We normalize the time horizon to \([0,1]\). A finite input
\(I=(J_1,\ldots,J_n)\) reveals jobs one at a time. Job \(J_j\) has
duration \(w_j\in(0,1]\) and demand \(h_j>0\). On its arrival, the
algorithm chooses a start \(s_j\in[0,1-w_j]\); the job then occupies
\([s_j,s_j+w_j)\). Starts are irrevocable and jobs cannot be
interrupted. Arrival order specifies when information is revealed,
not release times within the horizon. An input prefix is an initial
segment of the arrival sequence. The load and peak are
\[
L(t)=\sum_{j:\,s_j\le t<s_j+w_j}h_j,
\qquad \max_{0\le t<1}L(t).
\]
Write \(\ALG(I)\) for the online peak and \(\OPT(I)\) for the
smallest peak attainable when the entire input is known. The total
area \(A=\sum_jw_jh_j\) and maximum demand \(h_{\max}=\max_jh_j\)
satisfy
\begin{equation}\label{eq:basic-lower-bounds}
	A\le\OPT,\qquad h_{\max}\le\OPT.
\end{equation}
The first inequality follows by integration over the unit horizon;
the second follows by considering any single job. A job is
\emph{wide} if \(w_j>1/2\), and \emph{narrow} otherwise.
Let \(E_{\rm n}\) be the largest narrow-job demand. Maxima over
empty job sets are zero.

An absolute competitive guarantee has the form
\(\ALG(I)\le R\OPT(I)\) for every input, with no additive term.
For asymptotic guarantees, we use the normalization \(0<h_j\le1\),
as in~\cite{online-dsp-full}. Demands may still be unequal. The bound
one fixes the demand scale against which additive errors are measured.
%; it is distinct from the unit-demand restriction \(h_j=1\) for every job.
The asymptotic competitive ratio is the infimum of the coefficients
\(R\) for which there exists an input-independent constant \(C\) such that
\(\ALG(I)\le R\OPT(I)+C\). In particular,
\(\ALG\le R\OPT+o(\OPT)\) implies asymptotic ratio at most \(R\). 
%; it need not imply a constant additive term at coefficient exactly \(R\). 
%Bounding individual demands is essential, since otherwise scaling every demand would eliminate the effect of any fixed additive constant. 
For arbitrary positive demands, we also give a
bound with error measured in terms of \(h_{\max}\). Its relative error
vanishes when \(\OPT/h_{\max}\) tends to infinity, with no advance
knowledge of \(h_{\max}\). All absolute upper bounds in this paper,
including \(11/3\), allow arbitrary positive demands.

\iffalse 
For randomized algorithms we replace \(\ALG(I)\) by
\(\mathbb E[\ALG(I)]\), for each input \(I\) fixed independently of
the algorithm's choices. Thus all randomized guarantees use an
oblivious adversary. The objective is the expected peak of the
entire schedule. An adaptive adversary may choose the next job and
the stopping point from the jobs and placements observed so far.
Our adaptive lower bounds apply to deterministic algorithms. Running times count exact arithmetic operations and
comparisons; they are not bit-complexity bounds for arbitrary real
inputs. We write \(\ln\) for the natural logarithm.
\fi 

\subsection{Related work}

\paragraph{Origins and offline demand strip packing.}
Peak-demand scheduling has a substantial history preceding the recent
work on general online DSP. Early studies include Tang, Huang, Li, and
Wu~\cite{TangHLW2013}, Yaw, Mumey, McDonald, and Lemke~\cite{YawMML2014}, and Ranjan, Khargonekar, and
Sahni~\cite{RanjanKS2015}. The common-window,
non-preemptive problem is also known as \emph{non-preemptive peak
demand minimization}. Related smart-grid models allow jobs to be
interrupted and resumed~\cite{AlamdariEtAl2013}, or prescribe a separate
feasible execution window for each job~\cite{YawMumey2017}; those
changes alter the scheduling problem.

In offline DSP, all jobs are known before any placement is chosen.
An approximation factor \(R\) means that the returned peak is at most
\(R\OPT\) on every input. Two independent papers by
G\'alvez, Grandoni, Jabal Ameli, and Khodamoradi~\cite{GalvezGAK2021}
and by Deppert, Jansen, Khan, Rau, and Tutas~\cite{DeppertJKRT2021},
gave polynomial-time \((5/3+\varepsilon)\)-approximations for every
fixed \(\varepsilon>0\). Deppert et al. also obtained the offline
guarantee \((1+\varepsilon)\OPT+h_{\max}\) in a journal version~\cite{DeppertJKRT2023}.

Jansen, Rau, and Tutas studied DSP~\cite{JansenRT2024}.
They proved strong NP-hardness of approximation below \(5/4\) and
gave a \((5/4+\varepsilon)\)-approximation in pseudopolynomial time:
for fixed \(\varepsilon\), the running time is polynomial in the
number of jobs and the numerical values of the integer input, rather
than only its binary encoding length. This settles the approximation
threshold in that running-time regime, up to \(\varepsilon\).
For polynomial time, Eberle, Hommelsheim, Rau, and Walzer obtained a
\((3/2+\varepsilon)\)-approximation~\cite{EberleHRW2025},
approaching the known NP-hardness threshold of \(3/2\) already
established by Yaw et al.~\cite{YawMML2014}. These hardness thresholds
concern offline approximation without an additive error; they do not
give the same lower bounds for asymptotic online competitiveness.

\paragraph{Online appointment scheduling and bin packing.}
With unit demands, meaning \(h_j=1\) for every job, DSP is
\emph{minimum peak appointment scheduling}, also called
\emph{minimum peak job scheduling}, which has been studied by Escribe, Hu, and Levi~\cite{EscribeHL2025}. Their randomized algorithm has asymptotic competitive ratio at most \(3/2\). Smedira and Shmoys
improved it to \(16/11\)~\cite{smedira}. Balogh, D\'osa, Epstein, and
Je\.z proved an asymptotic lower bound of \(1.2691534\) for randomized
algorithms~\cite{balogh}. Their adaptive size-separation method
also motivates our deterministic lower bounds.

In bin packing, the durations must be partitioned into as few bins
as possible, with total duration at most one in each bin.
Its offline optimum equals the unit-demand DSP optimum: bins give
rows of consecutive jobs, and a unit-demand interval schedule
of peak \(H\) can be colored with \(H\) nonoverlapping rows by
assigning a free row at each start. An online DSP algorithm need
not commit to these row assignments. Hence upper bounds from
online bin packing transfer to unit-demand DSP, including the
optimal absolute bin-packing ratio \(5/3\)~\cite{balogh-absolute},
whereas bin-packing lower bounds do not automatically transfer.
Our randomized upper bound of \(1.469308\) concerns arbitrary demands
in \((0,1]\); it does not improve the stronger \(16/11\) bound for
the unit-demand restriction.

\paragraph{General online demand strip packing.}
Bruchhold, Eberle, Moneftsis, Rau, and Vesterlund study the general
list-arrival model with arbitrary positive demands,
obtaining a deterministic absolute upper bound of
\(4.263\)~\cite{online-dsp}. Their expanded December 2026 preprint~\cite{online-dsp-full}
improves the absolute bound to \(11/3\). We found the same algorithm independently and concurrently and present a shorter proof for its performance.
The preprint also gives, for each prescribed
\(\varepsilon>0\), a deterministic asymptotic bound
\(3/2+\varepsilon\). The latter guarantee
already handles arbitrary unequal positive demands: its additive error
is a constant depending on \(\varepsilon\) times \(h_{\max}\).

Our deterministic construction attains the limiting coefficient
\(3/2\) with one algorithm that chooses its resolution as jobs arrive.
It removes the prescribed accuracy parameter and gives a uniform
square-root remainder, including explicit constants under the
normalization \(h_j\le1\). We retain the general-input setting of
the earlier result. The improvement concerns attainment of \(3/2\)
and the quantitative guarantee for one algorithm; the numerical
benchmark \(3/2\) was already approached by the earlier family.
Our absolute analysis uses actual demands in a telescoping shelf estimate and
then randomizes the demand-class shift; the deterministic coefficient
\(11/3\) is also inherited from~\cite{online-dsp-full}.

\paragraph{Geometric strip packing.}
In geometric strip packing, each job is a rectangle whose horizontal
and vertical coordinates must both be fixed, without overlap or
rotation. A geometric packing induces a DSP schedule, but the
offline optima can differ. Consequently, its competitive ratio
cannot simply be transferred to DSP by changing the denominator.
For geometric strip packing, Yu, Mao, and Xiao establish the
absolute lower bound \((3+\sqrt5)/2\)~\cite{YuMX2016} and the
absolute upper bound \(6.4786\)~\cite{YuMX2017}.
Han, Iwama, Ye, and Zhang give a framework transferring suitable
online bin-packing algorithms to asymptotic strip-packing
algorithms~\cite{HanIYZ2016}. These results concern the additional
requirement of a contiguous vertical placement.

\paragraph{Makespan scheduling and inherited absolute lower bounds.}
For every positive integer \(m\), the restriction to durations \(1/m\)
has the known correspondence with online makespan minimization on
\(m\) identical machines, with demands as processing times. This
correspondence preserves offline optima and competitive guarantees,
including the randomized adversary model, even when DSP starts are
arbitrary real numbers~\cite{online-dsp-full}. Consequently, the
deterministic lower bound \(1.887111\) of Xiao and Tan~\cite{xiao-tan}
and the randomized lower bound \(e/(e-1)+1/715>1.583375\) of
Lin~\cite{lin} apply to absolute competitiveness for DSP. 
Similarly,
Janke's four-machine bound \(14350/8283>1.732464\) applies already
when every duration is \(1/4\)~\cite{janke-four}. These are inherited
absolute bounds; increasing the number of machines does not establish
an asymptotic DSP bound under bounded individual demands.

\subsection{Results and techniques}

Table~\ref{tab:dsp-results} separates the four competitive-ratio
notions. Its lower bounds apply to all algorithms in the
corresponding model; its upper bounds are attained by the
algorithms analyzed below.

\begin{table}[tbp]
	\centering
	\small
	\renewcommand{\arraystretch}{1.35}
	\begin{tabular}{@{}lll@{}}
		\toprule
		Competitive ratio & Lower bound & Upper bound\\
		\midrule
		Deterministic absolute &
		\(1.887111\)~\cite{xiao-tan} &
		\(11/3\) (Thm.~\ref{thm:absolute})\\
		Randomized absolute &
		\(\dfrac{e}{e-1}+\dfrac1{715}\)~\cite{lin} &
		\(3.182275\) (Thm.~\ref{thm:wider-classes})\\
		Deterministic asymptotic &
		\(4/3\) (Thm.~\ref{thm:dsp-marker-three}) &
		\(3/2\) (Thm.~\ref{thm:asymptotic-upper})\\
		Randomized asymptotic &
		\(1.315072^{\dagger}\) (Thm.~\ref{thm:randomized-lower}) &
		\(1.469308^{\dagger}\) (Thm.~\ref{thm:research-anchor})\\
		\bottomrule
	\end{tabular}
	\caption{Bounds for online demand strip packing. Asymptotic guarantees
		use \(h_j\le1\); the asymptotic lower bounds already hold for
		unit demands. A dagger denotes a result using exact rational data and a finite
		verification documented in the computational supplement~\cite{dsp-computations}. The randomized absolute
		lower bound exceeds \(1.583375\). Its upper bound is rounded
		upwards; the exact expression is given in Theorem~\ref{thm:wider-classes}.
		The randomized asymptotic lower bound is rounded down. The deterministic
		asymptotic algorithm also handles arbitrary positive demands, with error
		\(O(\sqrt{h_{\max}\OPT})\); see Corollary~\ref{cor:arbitrary-demands}.}
	\label{tab:dsp-results}
\end{table}

\paragraph{Absolute upper bounds.}
Alternating the fill direction between geometric demand classes
balances unused shelf width between the two ends of the horizon.
A telescoping estimate gives
\(\ALG\le2A+E_{\rm n}+H/3\), where \(H\) is the ceiling of the
highest narrow-job class. A fixed dyadic shift yields \(11/3\), and
a matching input shows tightness for that deterministic shelf rule.

The randomized construction developed in three steps. A uniform shift
of the dyadic classes first gave an expected bound below \(3.358343\).
An independent global reflection improved the analysis to \(3.235786\).
Widening the demand classes to ratio \(12/5\), while keeping both random
choices, gives our strongest absolute expected ratio:
\[
1+\frac{3\ln(3/2)+59/85}{\ln(12/5)}<3.182275.
\]
Section~\ref{sec:dsp-rand} presents this final algorithm and its complete
analysis. Narrow jobs use First Fit within their demand classes, with
alternating fill directions. A single fair bit reverses all directions
together; wide jobs start at zero. The random shift reduces the expected
cost of rounding demands, while reflection controls the interaction
between the narrow-job load and the wide-job load.

The analysis assigns a job of duration \(w\), demand \(h\), and class
ceiling \(M\) the charge \(w\max\{M,3h-M\}\). First Fit has at most
two shelves of occupied width below \(2/3\); their structure yields
a bound on the load at every time. For a fixed shift, write \(H\)
for the ceiling of the highest narrow class. If \(H\ge6\OPT/5\),
all jobs in that class have demand greater than \(\OPT/2\), so their
total duration is at most one and they fit on a single shelf.
Retaining its occupied width supplies the saving that compensates for
the other shifts. Combining these estimates with the area of wide jobs
bounds the peak before averaging either random choice. This avoids
interchanging a maximum with an expectation.

\paragraph{Asymptotic upper bounds.}
Our deterministic result applies to arbitrary positive demands:
\[
\ALG\le\frac32\OPT+O\!\left(\sqrt{h_{\max}\OPT}\right).
\]
Corollary~\ref{cor:arbitrary-demands} gives one online algorithm with
this guarantee for every input. It requires no accuracy parameter and
no advance estimate of the optimum, the maximum demand, or the number
of jobs. Its leading coefficient is exactly \(3/2\), and the displayed
remainder quantifies convergence as \(\OPT/h_{\max}\) grows. This is
an asymptotic guarantee; it does not assert absolute ratio \(3/2\).

The construction also gives a transparent finite-input bound. Under
the normalization \(h_j\le1\), its bounded-demand version satisfies
\[
\ALG\le\tfrac32\OPT+\tfrac{16}{5}\sqrt{1+\OPT}+24.
\]
The proof uses weighted interval coloring to decompose one offline
schedule into fractional rows of total duration at most one, then
bounds the target load of each row. Nested duration grids refine the
placement rule as area accumulates and retain all old balancing
counters, so each endpoint's error is charged only once. This gives
the explicit remainder without a finite table of phase counts.
For \(k\) distinct durations, a separate version has error
\(kh_{\max}\), without knowing the durations or \(k\) in advance.
Section~\ref{sec:randomized-profiles} gives a randomized construction
with the bound
\[
\mathbb E[\ALG]\le1.469308\OPT+
2\sqrt{802\OPT}+\frac{3243177}{26065}.
\]
It uses independent random placements for jobs longer than $1/401$
and deterministic shelves for shorter jobs. There are 48 tabulated
probability vectors; the other distributions are specified by one
formula on equal subdivisions of the horizon. An exact finite
certificate bounds the mean load, and an interval-deviation estimate
controls the expected increase from the mean load to the peak.

The guarantee concerns arbitrary demands in $(0,1]$ against an
oblivious adversary.

\paragraph{A deterministic asymptotic lower bound.}
Section~\ref{app:dsp-marker-three} gives a self-contained proof of $4/3$
using three batches in the ratio $1:2:2$, with durations close to
$1/16$, $1/8$, and $1/4$. Adaptive duration perturbations allow
long-job continuations to test earlier loads. Explicit offline
packings give eight inequalities, and counting the contribution
of each job to their weighted sum proves the bound.
The proof requires no external computation. A general framework
for such constructions is recorded in Appendix~\ref{sec:dsp-marker-framework}.

\paragraph{A randomized asymptotic lower bound.}
Section~\ref{sec:randomized-lower} gives a fixed family of inputs,
each containing at most three batches of unit-demand jobs.
Nonnegative weights on the loads at the different input prefixes
are passed back to their common earlier batches. Every possible
placement of an earlier job must collect a minimum total weight.
Explicit offline row packings bound the other side of the resulting
inequality. This proves an asymptotic lower bound of
\(1.315072694203\ldots\) against an oblivious adversary,
improving the published bound \(1.2691534\)~\cite{balogh}.
The complete rational certificate and its verifier are documented in
the computational supplement~\cite{dsp-computations};
Appendix~\ref{sec:literal-certificate} specifies the verification criteria.

\section{Absolute upper bounds}
\label{sec:absolute}

\subsection{Alternating First Fit}

Fix a shift \(U\in[0,1)\). Place each wide job at zero. Put narrow
jobs with demands in \((2^{U+k-1},2^{U+k}]\) in class \(k\), for
integers \(k\). A \emph{shelf} is an ordered list of jobs placed consecutively
within the unit horizon, from one specified end; its occupied width is
the sum of their durations. Maintain separate lists of shelves for
each class. Append an arriving job to the earliest shelf in its
class with enough space, opening a new shelf if necessary. This is the First Fit rule. Fill
shelves consecutively from the left in even classes and from the
right in odd classes. No shelf is closed. Jobs in different shelves
may overlap, and each contributes its actual demand on its interval.

The proof charges each class's load to its area and one term for
unused shelf width. Alternating the fill directions lets us sum those
terms without charging for all classes at the same endpoint.

\begin{lemma}\label{lem:shelf-class}
Let \(\beta\ge2\). For one left-filled class of narrow jobs with
demands in \([\ell,M]\) and \(M\le\beta\ell\), packed by First Fit,
the load at \(t\) is at most
\[
  \beta A_c+\max\{0,M-\beta\ell t\}\le \beta A_c+M(1-t),
\]
where \(A_c\) is the class area. The bound for right-filled shelves
uses \(1-t\) in place of \(t\).
\end{lemma}

\begin{proof}
Retain only the shelves covering \(t\), in creation order. If no
shelf covers \(t\), the bound holds. Write \(W_i,A_i\) for the
occupied width and area of retained shelf \(i\), and \(q_i\) for
the demand of its job covering \(t\). Charging \(\ell\) across
the first retained shelf gives \(q_1-\beta A_1\le M-\beta\ell W_1\).

For \(i>1\), the covering job did not fit in the preceding
retained shelf, so its width is greater than \(1-W_{i-1}\).
The job that opened shelf \(i\) had width at most \(1/2\) and
also did not fit on that earlier shelf, so \(W_{i-1}>1/2\).
Charge demand \(\ell\) across the entire occupied width and the
excess \(q_i-\ell\) across at least \(1-W_{i-1}\). This yields
\[
 q_i-\beta A_i+\beta\ell(W_i-W_{i-1})
 \le q_i(1-\beta+\beta W_{i-1})+\beta\ell(1-2W_{i-1})\le0.
\]
For the last inequality, the middle expression is affine in \(q_i\).
At \(q_i=\ell\) it equals \(\ell(1-\beta W_{i-1})\le0\), and at
\(q_i=\beta\ell\) it equals
\(\beta\ell(\beta-2)(W_{i-1}-1)\le0\).
Adding the first shelf's bound makes the width terms telescope.
The sum of \(q_i-\beta A_i\) is at most \(M-\beta\ell W_i\), where the
right-hand side uses the last retained shelf \(i\).
That shelf has \(W_i>t\), and the area of all the retained
shelves is at most \(A_c\). This proves the left-filled bound.
Reflection gives the right-filled bound away from endpoints.
The load is constant immediately to the right of each endpoint
and the bound is continuous, so the bound also holds there.
\end{proof}

\begin{lemma}\label{lem:shelf-peak}
If \(E_{\rm n}>0\), let \(H\) be the ceiling of the class containing
\(E_{\rm n}\). For every fixed shift and every prefix,
\begin{equation}\label{eq:shelf-peak}
 \ALG\le 2A+E_{\rm n}+H/3 .
\end{equation}
If there are no narrow jobs, then \(\ALG\le2A\).
\end{lemma}

\begin{proof}
At any point, the load of the wide jobs is at most twice their
area. If \(E_{\rm n}>0\), orient the narrow shelves so that the class
containing \(E_{\rm n}\) is left-filled. Use \(M=E_{\rm n}\) for this class
in Lemma~\ref{lem:shelf-class} with \(\beta=2\), since its demands exceed
\(H/2\ge E_{\rm n}/2\). For each lower class use its ceiling for \(M\).
The lower left-filled classes have total ceilings at most \(H/3\),
and the right-filled classes have total ceilings at most \(2H/3\).
These bounds sum the geometric progressions of ratio \(1/4\) on
each side. After charging twice the total area, the remaining load
at any point is at most
\[
 (1-t)(E_{\rm n}+H/3)+t(2H/3)\le E_{\rm n}+H/3,
\]
since \(E_{\rm n}>H/2\).
\end{proof}

\begin{theorem}\label{thm:absolute}
For every fixed shift, alternating First Fit satisfies
\[
 \ALG\le 2A+\tfrac53 E_{\rm n}\le \tfrac{11}{3}\OPT .
\]
Its absolute competitive ratio is exactly \(11/3\).
\end{theorem}

\begin{proof}
The upper bound follows from Lemma~\ref{lem:shelf-peak} using
\(H\le2E_{\rm n}\) and \(A,E_{\rm n}\le\OPT\).

For tightness, take \(U=0\). In the instance of
\cite[Lemma~6]{online-dsp-full}, the wide jobs stay outside the
shelves and the slim jobs fit in one shelf. To force a fresh shelf
for each slim job, use two narrow fillers in place of each wide job.

For odd \(k\ge3\), set \(h=2^{-k}\) and repeat the following triple
\(2/h-1\) times in order. A slim job of duration \(h/2\) and demand
\(h\) arrives first, followed by two fillers of duration
\(1/2-h/4\) and demand \(1/(2/h-1)\) each. All three are in
\((h/2,h]\) and their durations sum to one, so each triple fills one
shelf. Append jobs of duration \(h/4\) and demands
\(1+h,2^{-1},2^{-3},\dots,2^{-(k-2)}\). These occupy distinct
classes with the same fill direction as the triple class. They
therefore overlap each slim job near the common filled end, giving
\[
 \ALG\ge (2/h-1)h+(1+h)+\tfrac23(1-2h)
       =\tfrac{11}{3}-\tfrac43h.
\]

Offline, place all first fillers together and all second fillers
together immediately after them. Each group contributes load one.
The slim jobs fit consecutively in that same part of the horizon
because their total duration is \((2/h-1)h/2=1-h/2\), the combined
duration of the two filler groups. Of the remaining \(h/2\), give
the first half to the job of demand \(1+h\) and the second half
to all the other appended jobs. The resulting peak is \(1+h\),
which is optimal because one job has that demand. Letting \(k\)
grow proves tightness. For any other fixed shift \(U\), multiplying
all demands by \(2^U\) preserves the classes and the ratio.
\end{proof}

\subsection{A randomized algorithm}
\label{sec:dsp-rand}

Use the shelves and First Fit rule of Section~\ref{sec:absolute},
and again place every wide job at zero. The changes are wider demand
classes and two random choices made before the first arrival.

Before any arrival, choose $U$ uniformly from $[0,1)$ and independently
choose a bit that is zero or one with probability $1/2$ each. Put a
narrow job of demand $h$ in the unique class
\[
 ((12/5)^{U+k-1},(12/5)^{U+k}],\qquad k\in\mathbb Z,
\]
that contains $h$. Maintain a separate ordered list of shelves for
each class. Apply First Fit: append the job to the earliest created
shelf whose occupied width plus the new duration is at most one,
opening a new shelf if none exists. With bit zero, fill even classes
from the left and odd classes from the right; with bit one, reverse
all these directions. The bit remains fixed throughout the input.
Every start is chosen on arrival and remains unchanged. The algorithm
requires no estimate of the optimum or of future demands.

\begin{theorem}\label{thm:wider-classes}
For every finite input fixed independently of the algorithm's random
choices,
\[
 \mathbb E[\ALG]\le
 \left(1+\frac{3\ln(3/2)+59/85}{\ln(12/5)}\right)\OPT
 <3.182275\,\OPT.
\]
For every realization, $\ALG\le(2323/595)\OPT$.
\end{theorem}

We first bound the load of one demand class by a sum of job charges
and an error depending on time. We then sum these errors over the
alternating classes and average the two orientations. Retaining the
occupied width of the highest shelf compensates for shifts at which
that class cannot be treated as a single shelf.

\subsubsection{A weighted First Fit bound}

For a demand ceiling $M>0$ and $0<h\le M$, define
\[
 \phi_M(h)=\max\{M,3h-M\}.
\]
The charge of a job of duration $w$ and demand $h$ is $w\phi_M(h)$.
For a collection in one class, let $B$ be the sum of these charges.
Define the error function on $[0,1]$ by
\[
 g(t)=\begin{cases}
 \max\{1-t,2/3\},&0\le t<1/2,\\
 1-t,&1/2\le t\le1.
 \end{cases}
\]
Pointwise estimates below are used away from job endpoints and the
breakpoints of $g$. This suffices to bound the peak: for a finite
schedule of half-open job intervals, every attained load persists on
an interval of positive length immediately to the right.

\begin{lemma}\label{lem:random-weighted-class}
Suppose all durations are at most $1/2$ and all demands are at most
$M$. Left-filled First Fit shelves have load at most $B+Mg(t)$.
Right-filled shelves have load at most $B+Mg(1-t)$.
\end{lemma}
\begin{proof}
Scale demands so that $M=1$, and fix a point $t$. Retain the shelves
covering $t$, in creation order. For one retained shelf, write $W$ for
its occupied width and $q,u$ for the demand and duration of its job
covering $t$. Its charge is at least
\[
 W+(\phi_1(q)-1)u.
\]
If the preceding retained shelf has width $v$, First Fit gives
$u>1-v$. Use $v=1$ for the first retained shelf. Whenever $v\ge2/3$,
\begin{equation}\label{eq:random-weighted-telescope}
 W+(\phi_1(q)-1)u\ge q+W-v.
\end{equation}
For $q\le2/3$ this follows from $v\ge q$. For $q\ge2/3$, the
difference is at least
\[
 v-q+(3q-2)(1-v)=(1-q)(3v-2)\ge0.
\]
Summing \eqref{eq:random-weighted-telescope} cancels consecutive
occupied widths and leaves error at most one minus the final width.

Call a shelf underfilled if its final occupied width is less than
$2/3$. An underfilled shelf of width $x$ with a later shelf must have
$x>1/2$, since otherwise every narrow job would fit there. Every job
in a later shelf has duration greater than $1-x>1/3$. Such a shelf
has at most two jobs. A two-job shelf has width greater than $2/3$;
a one-job shelf has width at most $1/2$ and must be last, since any
subsequent narrow job would fit there. There are therefore at most
two underfilled shelves. If there are two, every shelf strictly
between them contains two jobs of duration greater than $1/3$.

Each such two-job shelf pays for its covering job directly. If their
demands are $q,q'$, its charge is at least
\[
 \frac{\phi_1(q)+\phi_1(q')}{3}
 \ge\frac{\phi_1(q)+1}{3}\ge q.
\]
If no underfilled shelf covers $t$, telescope through all retained
shelves. If one does, telescope through it and charge later two-job
shelves directly. These arguments leave error at most $1-t$, since
the last shelf in the telescoped part has occupied width greater than
$t$. They also apply if only the final underfilled shelf covers $t$.

Suppose both underfilled shelves cover $t$, and let $x\in(1/2,2/3)$
be the earlier one's width. Telescope through that shelf, leaving
error at most $1-x$, and charge the intermediate two-job shelves
directly. The final shelf consists of one job, of demand $r$ and
duration greater than $1-x$. Its charge is at least
$\phi_1(r)(1-x)$, so the total error is at most
\[
 1+r-x-\phi_1(r)(1-x).
\]
For $r\le2/3$ this equals $r$.
For $r\ge2/3$ it is
\[
 2-2r+(3r-2)x\le2-2r+(3r-2)\frac23=\frac23.
\]
Intermediate two-job shelves add no error. This case requires
$t<1/2$, so the two error bounds give exactly $g(t)$. Restore the
scale $M$ and reflect to obtain the right-filled bound.
\end{proof}

\begin{figure}[htbp]
\centering
\setlength{\unitlength}{0.7pt}
\begin{picture}(520,165)
\put(80,151){\makebox(0,0){$0$}}
\put(185,155){\makebox(0,0){$t=0.35$}}
\put(380,151){\makebox(0,0){$1$}}
\put(450,151){\makebox(0,0){Occupied width}}
\put(2,128){\makebox(66,0)[l]{Shelf 1}}
\put(2,93){\makebox(66,0)[l]{Shelf 2}}
\put(2,58){\makebox(66,0)[l]{Shelf 3}}
\put(2,23){\makebox(66,0)[l]{Shelf 4}}
\put(80,117){\framebox(300,22){}}
\put(80,117){\framebox(96,22){$0.32$}}
\put(176,117){\framebox(96,22){$0.32$}}
\put(80,82){\framebox(300,22){}}
\put(80,82){\framebox(111,22){$0.37$}}
\put(191,82){\framebox(111,22){$0.37$}}
\put(80,47){\framebox(300,22){}}
\put(80,47){\framebox(111,22){$0.37$}}
\put(191,47){\framebox(111,22){$0.37$}}
\put(80,12){\framebox(300,22){}}
\put(80,12){\framebox(111,22){$0.37$}}
\put(450,128){\makebox(0,0){$0.64<2/3$}}
\put(450,93){\makebox(0,0){$0.74$}}
\put(450,58){\makebox(0,0){$0.74$}}
\put(450,23){\makebox(0,0){$0.37<2/3$}}
\multiput(185,8)(0,6){23}{\line(0,1){3}}
\end{picture}
\caption{First Fit on the duration sequence
$0.32,0.32,0.37,0.37,0.37,0.37,0.37$, with all jobs in one
demand class. The numbers inside the boxes are durations, not demands.
The first shelf leaves width $0.36$, so every later duration-$0.37$
job must use another shelf. Exactly two shelves have occupied width
below $2/3$, and both cover the marked time. The shelves between them
each contain two jobs, as used in the one-class estimate.}
\label{fig:underfilled-shelves}
\end{figure}
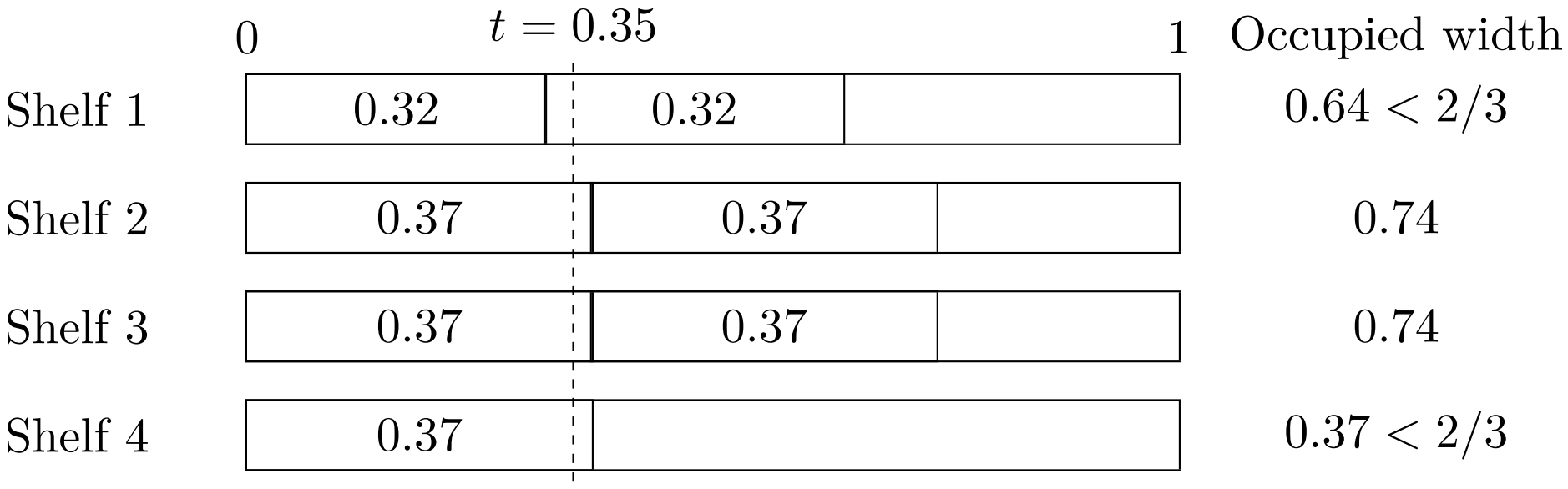

\subsubsection{Combining demand classes and orientations}

If there are no narrow jobs, all jobs overlap at $1/2$ in every
schedule, so placing them at zero is optimal. Otherwise measure
demands in units of $\OPT$. This translates the uniform logarithmic
shift modulo one and may reverse class parity; the independent fair
reflection preserves the distribution. We may therefore take $\OPT=1$.
Retain $E_{\rm n}$ for the largest narrow demand. For a fixed shift,
let $H$ be the ceiling of its class, so $5H/12<E_{\rm n}\le H$.

Let $A_{\rm n},A_{\rm w}$ be the total areas of the narrow and wide
jobs, respectively, and let $D$ be the sum of the wide-job demands.
Their load at time $t$ is denoted by $D(t)$; since all wide jobs start
at zero, it equals the sum of their demands over durations greater
than $t$. The elementary lower bounds on the optimum give
\[
 E_{\rm n},D\le1,\qquad A_{\rm n}+A_{\rm w}\le1.
\]
Also $D(t)\le D$ and
\begin{equation}\label{eq:random-wide-area}
 A_{\rm w}\ge D/2,\qquad
 A_{\rm w}\ge D/2+(t-1/2)D(t)\quad(t>1/2).
\end{equation}
For the second inequality, charge duration $t$ to jobs covering $t$
and duration $1/2$ to the remaining wide jobs.

Let $B(U)$ be the sum of $w\phi_M(h)$ over all narrow jobs, using
each job's class ceiling $M$. Define the constant
\[
 c=\frac{3\ln(3/2)+2/5}{\ln(12/5)}.
\]
For each fixed demand $h$, the ratio of its class ceiling to $h$ has
density $1/(x\ln(12/5))$ on $1\le x\le12/5$. Integrating that
density and the two branches of $\max\{x,3-x\}$ gives
\begin{equation}\label{eq:wider-means}
 \mathbb E[H]=\frac{7E_{\rm n}}{5\ln(12/5)},\qquad
 \mathbb E[B(U)]=cA_{\rm n}.
\end{equation}

Call a shift good if $H\ge6/5$, and exceptional otherwise. In a good
shift, every highest-class demand exceeds $5H/12\ge1/2$. Such jobs
cannot overlap in an optimal schedule of peak one, so their total
duration is at most one and First Fit places them on one shelf.
For exceptional shifts, replace $\phi_H(h)$ by $\phi_{E_{\rm n}}(h)$
for jobs in the highest class only. Denote the resulting total charge
by $C(U)$; for good shifts $C(U)=B(U)$.

For now suppose $E_{\rm n}\ge2/3$ and orient the highest class to
the left. The ceilings of lower left-filled classes sum to at most
$25H/119$, and those of right-filled classes to at most $60H/119$.
These are geometric sums with ratio $(5/12)^2$, including empty
classes. Lemma~\ref{lem:random-weighted-class} therefore bounds their
total load minus charge by
\[
 F(t)=\frac{25H}{119}g(t)+\frac{60H}{119}g(1-t).
\]
Its affine pieces on the intervals separated by $1/3,1/2,2/3$ give
$F(t)\le60H/119$ and $F(t)\le25H/119+55Ht/119$.
For a good shift, the highest shelf's charge is at least $H$ times
its occupied width. At a covered point this width exceeds $t$, so
the narrow load is at most
\begin{equation}\label{eq:wider-good-envelope}
 C(U)+\max\{60H/119,\ E_{\rm n}+25H/119-64Ht/119\}.
\end{equation}
For an exceptional shift, apply Lemma~\ref{lem:random-weighted-class}
to the highest class with ceiling $E_{\rm n}$. The error is then
$(E_{\rm n}+25H/119)g(t)+(60H/119)g(1-t)$. For any
$a\ge3b/2\ge0$, the four pieces of $g$ give
\[
 ag(t)+bg(1-t)\le\max\{b,\ a-(2a/3-b)t\}.
\]
Here the condition holds because $H/E_{\rm n}<9/5<119/65$.
Thus \eqref{eq:wider-good-envelope} remains valid with slope
$2E_{\rm n}/3-130H/357$ in place of $64H/119$. Both slopes are
nonnegative. Reflecting gives the right-oriented bounds.

For the midpoint term arising when averaging orientations, define
\[
 T(U)=\begin{cases}
 E_{\rm n}+9H/119,&H\ge6/5,\\
 5E_{\rm n}/6+215H/714,&H<6/5.
 \end{cases}
\]
To combine the right-oriented bound with wide jobs, observe that for
any nonnegative slope $s$,
\[
 D(t)-2A_{\rm w}+st\le\max\{s/2,s-D\}.
\]
For $t\le1/2$, this follows from $D(t)\le D\le2A_{\rm w}$.
For $t>1/2$, \eqref{eq:random-wide-area} bounds the left side by
$(1-2t)D+st$; this is affine in $t$, with endpoint values $s/2,s-D$.
Apply this with the two slopes just obtained. The right-oriented peak
is at most $C(U)$ plus the maximum of
\[
 D+60H/119,\quad
 2A_{\rm w}+2T(U)-E_{\rm n}-25H/119,\quad
 2A_{\rm w}+E_{\rm n}+25H/119-D.
\]
The left-oriented peak is at most $D+C(U)+E_{\rm n}+25H/119$.
Conditional on $U$, the independent bit chooses these orientations
with equal probability. Averaging the two peak bounds gives
\begin{equation}\label{eq:wider-three-terms}
 \mathbb E[\ALG\mid U]\le C(U)+\max\left\{
 \begin{aligned}
 &D+E_{\rm n}/2+5H/14,\\
 &D/2+A_{\rm w}+T(U),\\
 &A_{\rm w}+E_{\rm n}+25H/119
 \end{aligned}\right\}.
\end{equation}

\subsubsection{The cost of the exceptional shifts}

For a real number $r$, write $r_+=\max\{r,0\}$ for its positive part.
For $1\le x\le12/5$, comparison of the two branches defining $\phi$
shows that the positive part of
$(\phi_{E_{\rm n}}(h)-\phi_{xE_{\rm n}}(h))/h$, maximized over $0<h\le E_{\rm n}$, is at most
\[
 k(x)=\begin{cases}
 (3/2)(1-1/x),&1\le x\le3/2,\\
 2-x,&3/2\le x\le2,\\
 0,&2\le x\le12/5.
 \end{cases}
\]
Its integral with logarithmic measure is
\[
 \int_1^{12/5}\frac{k(x)}x\,dx
 =2\ln2-\tfrac12\ln(3/2)-1<\frac15.
\]
Consequently, whether the highest charge is replaced on all shifts or
only on the exceptional shifts,
\begin{equation}\label{eq:wider-coarse-charge}
 \mathbb E[C(U)]\le
 \left(c+\frac1{5\ln(12/5)}\right)A_{\rm n}.
\end{equation}

For the remaining analysis with $E_{\rm n}\ge2/3$, define
$z=6/(5E_{\rm n})$. The exceptional shifts are exactly those with
$1\le H/E_{\rm n}<z$, and $6/5\le z\le9/5$.
For $E_{\rm n}\ge3/4$ there is a stronger charge estimate. An increased charge is
possible only for $h>(E_{\rm n}+H)/3\ge1/2$. Such jobs cannot overlap in an
optimal schedule of peak one, so their total duration is at most one.
Also $\phi_{E_{\rm n}}(h)-\phi_H(h)\le H-E_{\rm n}$. Integration gives
\begin{equation}\label{eq:wider-fine-charge}
 \mathbb E[C(U)-B(U)]\le
 \frac{E_{\rm n}(z-1-\ln z)}{\ln(12/5)}.
\end{equation}

\subsubsection{Retaining the occupied width of the highest shelf}

For a good shift, let $W$ be the occupied width of the highest shelf.
At a covered point, $t<W\le1$, and hence its load minus charge, together
with the lower-class error, is at most
\[
 E_{\rm n}-HW+F(t)\le E_{\rm n}+25H/119-(64H/119)W.
\]
Elsewhere the error is at most $60H/119$. Since
$E_{\rm n}-35H/119\ge25H/204$ and $64/119\ge25/204$, the narrow peak,
in either orientation, is therefore at most
\begin{equation}\label{eq:wider-width-gain}
 B(U)+E_{\rm n}+25H/119-25HW/204.
\end{equation}
Define $G(U)=25HW/204$ for a good shift, and $G(U)=0$ otherwise.
For every shift the narrow peak is at most $C(U)+E_{\rm n}+25H/119-G(U)$.

\begin{lemma}\label{lem:wider-cancellation}
If $E_{\rm n}\ge9/10$, then $\mathbb E[C(U)-B(U)]\le\mathbb E[G(U)]$.
\end{lemma}
\begin{proof}
We prove the comparison separately for each job and then add it.
For a job of demand $h$, put $y=h/E_{\rm n}$. If $y\le2/3$, its charge
cannot increase. Otherwise $y>2/3$ and $6/5\le z\le4/3$.
Define $J(u)=u-1-\ln u$ for $u\ge1$.
An increased charge requires $H/E_{\rm n}<3y-1$. Its expectation, per unit
of this job's duration, is at most
\[
 \frac{E_{\rm n}}{\ln(12/5)}J(\min\{z,3y-1\}).
\]
The job belongs to the highest class precisely when $H/E_{\rm n}<(12/5)y$.
Its expected contribution to $G$, per unit duration, is therefore
\[
 \frac{25E_{\rm n}}{204\ln(12/5)}\bigl((12/5)y-z\bigr).
\]
The last factor is positive. We compare the two remaining expressions.
For $y\ge(1+z)/3$ it is enough to check
\[
 J(z)\le\frac{5(4-z)}{204}.
\]
Indeed, $J(z)\le J(4/3)\le1/21<10/153\le5(4-z)/204$.
Here $\ln(4/3)\ge2/7$ follows from
$\ln(1+u)\ge2u/(2+u)$ for $u\ge0$; the difference is zero
at zero and has derivative $u^2/((1+u)(2+u)^2)\ge0$.
On $2/3\le y\le(1+z)/3$, the difference
$J(3y-1)-(25/204)((12/5)y-z)$ is convex. It is nonpositive at
both endpoints, by the preceding calculation and $J(1)=0$.
It is therefore nonpositive throughout the interval. This proves
the per-job comparison and the lemma.
\end{proof}

\subsubsection{Averaging and comparison with the optimum}

\begin{proof}[Proof of Theorem~\ref{thm:wider-classes}]
First suppose $E_{\rm n}\ge2/3$. When $D>0$, divide the wide load by $D$,
so its total demand becomes one and its area becomes $A_{\rm w}/D$.
With narrow placements fixed, the peak is a convex function of the
multiplier of this wide load: it is the maximum of affine functions.
The original peak is thus at most $1-D$ times the narrow-only peak
plus $D$ times the peak with this total-one wide load.

For the latter peak, \eqref{eq:wider-three-terms} gives, after averaging
the reflection bit, the bound
\[
 C(U)+1+\max\{E_{\rm n}/2+5H/14,T(U)\}+A_{\rm w}/D-1/2.
\]
To see this, first set $A_{\rm w}/D=1/2$; the third branch is no
larger than the second. Increasing the area by $a$ increases the
maximum by at most $a$. The formula is used only when $D>0$.

For a good shift, the remaining maximum is bounded by the chord
\begin{equation}\label{eq:wider-chord}
 \max\{E_{\rm n}/2+5H/14,E_{\rm n}+9H/119\}
 \le1457E_{\rm n}/1666+335H/1666.
\end{equation}
Its maximum is convex in $H/E_{\rm n}\in[1,12/5]$, and this line joins
the endpoint values. An exceptional shift increases the second
argument by $-E_{\rm n}/6+23H/102>0$. It is enough to add this increase
to the chord. Its expectation is
\[
 \frac{E_{\rm n}}{\ln(12/5)}
       \left(-\frac{\ln z}{6}+\frac{23(z-1)}{102}\right).
\]

Combine the convexity bound with \eqref{eq:wider-width-gain}.
Use $\mathbb E[B(U)]=cA_{\rm n}$, $A_{\rm n}\le1-A_{\rm w}$,
$c>1$, and $A_{\rm w}\ge D/2$.
The resulting bound is a convex combination, with coefficients
$1-D,D$, of the following two expressions:
\begin{align*}
 &c+E_{\rm n}+\frac{5E_{\rm n}}{17\ln(12/5)}
             +\mathbb E[C(U)-B(U)-G(U)],\\
 &1+\frac c2+\frac{1457E_{\rm n}}{1666}
   +\frac{E_{\rm n}}{\ln(12/5)}
       \left(\frac{469}{1666}-\frac{\ln z}{6}
                                    +\frac{23(z-1)}{102}\right)
             +\mathbb E[C(U)-B(U)].
\end{align*}
For $D=0$, only the first expression is needed, directly from the
narrow bound. This argument retains the occupied-width saving before
any expectation or interpolation is taken.

If $E_{\rm n}\ge9/10$, Lemma~\ref{lem:wider-cancellation} makes the extra
expectation in the first expression nonpositive. This expression
increases with $E_{\rm n}$ and at $E_{\rm n}=1$ equals
$1+(3\ln(3/2)+59/85)/\ln(12/5)$.
For the second expression use \eqref{eq:wider-fine-charge}, giving
\begin{equation}\label{eq:wider-wide-endpoint}
 1+\frac c2+\frac{1457E_{\rm n}}{1666}
 +\frac{E_{\rm n}}{\ln(12/5)}
       \left(\frac{469}{1666}+\frac{125(z-1)}{102}
                                      -\frac76\ln z\right).
\end{equation}
This increases with $E_{\rm n}$ throughout $[3/4,1]$: its derivative is
\[
 \frac{1457}{1666}
 +\frac{469/1666-1/17-(7/6)\ln z}{\ln(12/5)}>0
 \qquad(6/5\le z\le8/5).
\]
Its value at $E_{\rm n}=1$ is below $3.157$.

If $3/4\le E_{\rm n}\le9/10$, omit the nonnegative saving $G$ and use
\eqref{eq:wider-fine-charge} in both expressions. The first is at most
\[
 c+E_{\rm n}+\frac{E_{\rm n}(5/17+z-1-\ln z)}{\ln(12/5)}.
\]
Its derivative is $1+(5/17-\ln z)/\ln(12/5)>0$ on this range,
and its value at $E_{\rm n}=9/10$ is below $3.096$.
The second still satisfies \eqref{eq:wider-wide-endpoint}.
If $2/3\le E_{\rm n}\le3/4$, instead use \eqref{eq:wider-coarse-charge},
omit $G$, and use $z\le9/5$ in the chord correction. The two endpoint
bounds are, respectively, at most
\begin{align*}
 &c+\frac1{5\ln(12/5)}+\frac34
                           \left(1+\frac5{17\ln(12/5)}\right),\\
 &1+\frac12\left(c+\frac1{5\ln(12/5)}\right)
 +\frac34\left[\frac{1457}{1666}
 +\frac{469/1666-(\ln(9/5))/6+(23/102)(4/5)}{\ln(12/5)}\right].
\end{align*}
Both are below $3.08$.

It remains to handle $E_{\rm n}\le2/3$. In this case replace the highest
charge by $\phi_{E_{\rm n}}$ on every shift. Write $a=E_{\rm n}+25H/119$ and $b=60H/119$ for the two
coefficients of the error bound $ag(t)+bg(1-t)$. Since $a\ge b$,
its supremum is $\max\{a,2a/3+b/2\}$.
Since $H\le12E_{\rm n}/5$, this is at most
$E_{\rm n}+25H/119+37E_{\rm n}/357$.
The coefficient $c+1/(5\ln(12/5))$ in
\eqref{eq:wider-coarse-charge} exceeds two. Using
$A_{\rm n}+D/2\le1$ therefore bounds the expected peak by
\[
 c+\frac1{5\ln(12/5)}
   +\frac23\left(1+\frac5{17\ln(12/5)}+\frac{37}{357}\right)<3.04.
\]
All decimal comparisons above are strict. They can be checked using
the following rational bounds, valid for $1\le x\le12/5$. With
$u=(x-1)/(x+1)$, the geometric series gives
\[
 0\le\ln x-2\sum_{j=0}^{9}\frac{u^{2j+1}}{2j+1}
 \le\frac{2u^{21}}{21(1-u^2)}.
\]
The computational supplement~\cite{dsp-computations} also checks these
expressions with exact rational arithmetic. Thus the comparisons require no numerical
optimization or unproved approximation.

\paragraph{The bound for each realization.}
We finish by proving the stated guarantee for every fixed shift and
orientation. Lemma~\ref{lem:shelf-class} with $\beta=12/5$ bounds the load of a
left-filled class by $(12/5)A_c+M(1-t)$; reflection gives the
right-filled bound.

Apply this estimate with $M=E_{\rm n}$ for the highest class and
with the class ceiling for every lower class. The summed error is
at most $(E_{\rm n}+25H/119)(1-t)+(60H/119)t$, or its reflection.
Since $E_{\rm n}\ge5H/12>35H/119$, its supremum is
$E_{\rm n}+25H/119$. Thus the peak is at most
\[
 D+\frac{12}{5}A_{\rm n}+E_{\rm n}+\frac{25H}{119}
 \le\frac{12}{5}+1+\frac{60}{119}=\frac{2323}{595}.
\]
Here $A_{\rm n}\le1-D/2$ implies
$D+(12/5)A_{\rm n}\le12/5$, and $H\le(12/5)E_{\rm n}\le12/5$.
Restoring the demand scale proves both claims of the theorem.
\end{proof}

All statements apply to every fixed input prefix. The expectation
guarantee assumes that the input, including its stopping point, is
independent of the random choices. Throughout the proof, peaks are
bounded before expectation is taken.

\section{Asymptotic algorithms}

\subsection{A parameter-free deterministic upper bound}
\label{sec:asymptotic-upper}

The result of this section applies to general inputs. For arbitrary
positive demands, Corollary~\ref{cor:arbitrary-demands} gives one
deterministic online algorithm satisfying
\[
 \ALG\le\frac32\OPT+ O\!\left(\sqrt{h_{\max}\OPT}\right),
\]
with no accuracy parameter or advance bound on the demands or optimum.
We first prove an explicit remainder under the normalization
\(h_j\le1\), then remove that bound by running separate copies on
dyadic demand classes. The leading coefficient remains \(3/2\).

\begin{theorem}\label{thm:asymptotic-upper}
For demands $h_j\le1$, one deterministic online algorithm satisfies
\[
 \ALG\le\frac32\OPT+\frac{16}{5}\sqrt{1+\OPT}+24.
\]
It requires neither an accuracy parameter nor an estimate of the final
optimum. Only durations greater than $1/3$ are rounded.
\end{theorem}

The short-duration classes remain fixed throughout the input. Longer
durations use two endpoint placements, balanced by actual demand. This
reduces both the number of classes requiring refinement and the error
charged to each such class.

\begin{lemma}[Weighted interval coloring]\label{lem:coloring}
Given a DSP schedule of peak $H$, one can assign each job $j$ a finite
union $S_j$ of half-open intervals in $[0,H)$, of total length $h_j$, such
that simultaneously active jobs have disjoint sets. A point $y\in[0,H)$ is called a \emph{color}; the jobs assigned that
color, namely those with $y\in S_j$, have total duration at most one.
\end{lemma}
\begin{proof}
Sweep job endpoints in increasing time, processing ends before starts
at a shared endpoint. At a start, the unused part of $[0,H)$ has length
at least the new demand. Assign that much unused space, as a finite union
of half-open intervals, and retain it until the job ends. Jobs assigned
the same point $y$ have disjoint execution intervals, so their durations
sum to at most one.
\end{proof}

\subsubsection{The placement rule}

The algorithm uses three duration ranges. A \emph{bounding interval} is
a feasible interval whose length is at least the job's actual duration;
a job assigned to it starts at its left endpoint. Bounding intervals
are used only for analysis and for specifying starts.

\paragraph{Durations at most $1/18$.}
Partition the horizon into three consecutive blocks of length $1/3$.
Their target area proportions, in order, are $3/8,1/4,3/8$.
Maintain the area assigned to each block. Assign the next job to a block
minimizing assigned area divided by its target proportion, breaking ties
from left to right.

Inside each block, run Next Fit in the demand classes
$((9/10)^{k+1},(9/10)^k]$, $k=0,1,\ldots$. Each class has one open
shelf of width $1/3$. Append jobs from the left until the next job would
not fit, then close that shelf and open another. No job moves.

Let $A_{\rm tiny}$ be the area of these jobs. Define their target load
to be $\kappa(t)A_{\rm tiny}$, where
\[
 \kappa(t)=\begin{cases}
 3/2,&0\le t<1/3\text{ or }2/3\le t<1,\\
 1,&1/3\le t<2/3.
 \end{cases}
\]
The actual load exceeds this target by at most $92/9$ at every point.
Indeed, each job has area at most $1/18$, so a block of target proportion
$\rho$ receives at most $\rho A_{\rm tiny}+1/18$ area. A closed shelf
of ceiling $M$ has area greater than
$(9/10)(1/3-1/18)M=M/4$. Closed shelves therefore cost at most four
times the assigned area. The open ceilings sum to
$\sum_{k\ge0}(9/10)^k=10$. Thus the load is at most
$4\rho A_{\rm tiny}+2/9+10$, as claimed.

\paragraph{Durations in $(1/18,1/3]$.}
For $q=\lfloor1/w\rfloor\in\{3,\ldots,17\}$, partition the horizon
into $q$ cells of length $1/q$. These cells are the bounding intervals.
Give every cell weight $w$ and add $(1-qw)/2$ to each of the two edge
cells. The weights are nonnegative and sum to one.

For each class $q$ and each cell, maintain its assigned demand and its
target demand. When a job of demand $h$ arrives, increase every target
by $h$ times that cell's weight. Assign the job to a cell minimizing
assigned demand minus the updated target, breaking ties from left to
right. The sum of these differences is $-h$, so the chosen difference
is at most $-h/q$. After assignment it is at most $h(1-1/q)\le1-1/q$.
Unchosen differences cannot increase. Thus assigned demand exceeds
target demand by at most $1-1/q$ in each cell. At any point only one
cell of a class contributes, so the 15 classes together cost at most
$\sum_{q=3}^{17}(1-1/q)$ above their target load.

For a unit-demand job, its target load is the sum of the weights of
the cells covering the point. This is at most $3w/2$ everywhere and
equals $w$ outside the two edge cells: use $1-qw<w$.

\paragraph{Durations greater than $1/3$.}
Let $A_{\rm past}$ be the area of all preceding jobs. Assign the next
job to phase $r$, where
\[
 6\cdot4^r\le6+A_{\rm past}<6\cdot4^{r+1}.
\]
The rounding endpoints in this phase are
\[
 \frac13(3/2)^{i/(3\cdot2^r)}\quad(1\le i\le3\cdot2^r),\qquad
 \frac12\,2^{i/(5\cdot2^r)}\quad(1\le i\le5\cdot2^r).
\]
Round $w$ up to the first endpoint $u\ge w$ in its range. Then
\[
 w\le u\le(1+\delta_r)w,\qquad
 \delta_r=2^{1/(5\cdot2^r)}-1.
\]
The second range determines the larger rounding factor, since
$(3/2)^5<2^3$. Every old endpoint is also an endpoint of every later
grid: doubling $i$ preserves its value when $r$ increases by one.

For each endpoint $u$, maintain one pair of demand counters throughout
the input, including across phases. The two bounding intervals start at
zero and at $1-u$, and both have length $u$. Assign the arriving job to
the start with smaller assigned demand, breaking ties toward zero.
The difference between its two counters remains at most one. Give both
options target weight $1/2$. Where exactly one bounding interval
contributes, actual load exceeds target load by at most $1/2$; where
both contribute, their totals agree. Thus each distinct endpoint costs
at most $1/2$. Through phase $R$ there are only $8\cdot2^R$ possible
endpoints, because the grids are nested. No counters are restarted.

\subsubsection{Comparison with one optimal schedule}

The target load of a collection is the sum of its unit-demand target
loads, with tiny durations charged at density $\kappa(t)$.
Its \emph{charged duration} is the sum of the actual durations of cell
jobs and tiny jobs and the rounded durations of endpoint jobs.
If a collection has at most one wide job and charged duration $W$, its
target load at every point is at most
\begin{equation}\label{eq:refined-width-surplus}
 \frac32\max\{1,W\}.
\end{equation}
This assertion permits different jobs to use different phases.

To prove it, charge cell profiles and tiny durations at rate at most
$3/2$ times duration. A narrow endpoint profile contributes at most
$1/2\le3u/2$. A wide endpoint profile satisfies the same bound unless
$1/2<u<2/3$ and both its intervals cover the point. In that exceptional
case the point lies in the central third. Every cell profile contributes
exactly its actual duration there, and the tiny density is one.
If no narrow endpoint profile contributes, the load is at most
$1+W-u\le W+1/2\le(3/2)\max\{1,W\}$.
Otherwise a contributing narrow endpoint duration is at least $1-u$.
Its profile and the wide profile contribute at most $3/2$, and their
charged durations sum to at least one. Charge the other profiles
individually at rate $3/2$. This proves \eqref{eq:refined-width-surplus}.

Apply Lemma~\ref{lem:coloring} to one optimal schedule. In each color,
actual durations sum to at most one, and at most one is wide. Rounding
preserves this distinction. The charged duration exceeds the actual
sum only by the rounding of jobs longer than $1/3$.
Integrating \eqref{eq:refined-width-surplus} over all colors therefore
bounds the global target load by
\[
 \frac32\OPT+\frac32\sum_r\delta_r A_r,
\]
where $A_r$ is the area of all jobs received in phase $r$; including
shorter jobs only increases this upper bound. If $R$ is the last phase, the placement errors give
\begin{equation}\label{eq:refined-phase-error}
 \ALG\le\frac32\OPT+
 \frac32\sum_r\delta_r A_r+4\cdot2^R+24.
\end{equation}
The last constant bounds $\sum_{q=3}^{17}(1-1/q)+92/9<24$.

\subsubsection{Summing the errors}

\begin{proof}[Proof of Theorem~\ref{thm:asymptotic-upper}]
The empty input has peak zero. Otherwise let $A$ be the final area and
$R$ the phase of the last job, including short jobs for this accounting.
Put $x=(6+A)/(6\cdot4^R)-1$. Each job has area at most one,
so $0\le x<3+1/(6\cdot4^R)\le19/6$.

For $0\le z\le3/16$, the exponential series gives
$e^z-1\le z+(8/15)z^2$: indeed $n!\ge2\cdot3^{n-2}$ for $n\ge2$,
so the tail is at most $z^2/(2(1-z/3))$. Since
$\ln2<25/36$, this implies
\[
 \delta_r\le\frac5{36\cdot2^r}+\frac5{486\cdot4^r},
 \qquad \delta_0<\frac3{20}.
\]
The logarithmic inequality follows, for example, by integrating the
geometric series in
$\ln2=2\sum_{k\ge0}((2k+1)3^{2k+1})^{-1}$ and bounding its tail.

View $\delta_r$ as a decreasing step function of preceding area, with
jumps at $6(4^r-1)$, holding its last value constant after the final
threshold. The sum $\sum_r\delta_r A_r$ uses the value at the start of
each job's area increment. Relative to the integral, crossing a downward
jump adds at most the jump size, since an increment is at most one.
The total excess is at most $\delta_0-\delta_R<3/20$. Integrating the
preceding rational bound over the complete and final partial phases gives
\[
 \frac32\sum_r\delta_r A_r+4\cdot2^R
 \le 2^R\left(\frac{31}4+\frac{5x}4\right)
       +\frac5{18}R+\frac5{54}x-\frac{141}{40}.
\]
The elementary inequality $R\le2^{R-2}+2$, proved by induction,
and $x\le19/6$ bound the right side by
\[
 2^R\left(\frac{563}{72}+\frac{5x}4\right)-\frac52
 \le\frac{16}{5}\sqrt{6+A}-\frac52.
\]
For the last inequality, rationalize $\sqrt{1+x}-1$ to check
$563/72+5x/4\le(563/72)\sqrt{1+x}$ on this range, then use
$(563/72)^2<6(16/5)^2$.
If $R\ge1$, then $A\ge18$ and
\[
 \frac{16}{5}\bigl(\sqrt{6+A}-\sqrt{1+A}\bigr)
 =\frac{16}{\sqrt{6+A}+\sqrt{1+A}}<2.
\]
The error is therefore at most $(16/5)\sqrt{1+A}$.

For $R=0$, the endpoint error is at most $\min\{4,3A/2\}$.
To see the second bound, its error at one endpoint is at most half the
largest demand assigned there, and every such job has duration greater
than $1/3$; add this over the endpoints. The rounding error is at most
$9A/40$, and $0\le A<19$. Directly on the two intervals cut at $A=8/3$,
\[
 \min\{4,3A/2\}+9A/40\le(16/5)\sqrt{1+A}.
\]
On the first interval divide by $\sqrt{1+A}$ and use monotonicity of
$A/\sqrt{1+A}$; on the second, the difference between the left and
right sides is convex, so checking its two endpoints suffices.
Finally $A\le\OPT$, and \eqref{eq:refined-phase-error} proves the theorem.
\end{proof}

\begin{corollary}\label{cor:arbitrary-demands}
For arbitrary positive demands, a single deterministic online algorithm
requires neither an accuracy parameter nor advance estimates of
\(h_{\max}\), \(\OPT\), or the number of jobs, and satisfies
\[
 \ALG\le\frac32\OPT+O\!\left(\sqrt{h_{\max}\OPT}\right),
\]
with an absolute constant in the error term. In particular,
\[
 \frac{\ALG}{\OPT}\le\frac32+O\!\left(\sqrt{h_{\max}/\OPT}\right).
\]
Thus its asymptotic ratio is at most \(3/2\) as \(\OPT/h_{\max}\)
tends to infinity.
\end{corollary}
\begin{proof}
Put each job in its unique dyadic demand class $(H/2,H]$, whose ceiling
$H$ is a power of two. Create a copy of the preceding algorithm when
a class first receives a job, and feed that copy demands divided by
$H$. Each arriving demand determines its own class, so the construction
uses no information about future demands and never restarts a copy.
Apply Lemma~\ref{lem:coloring} once to an optimal schedule of the
entire input. Each color contains jobs of total duration at most one,
across all demand classes. The comparison
\eqref{eq:refined-width-surplus} permits different rounding phases,
so it bounds the sum of all classes' target loads by $(3/2)\OPT$
plus their rounding errors. Thus the leading term is charged only once.

Let $A_H$ be the area in the class of ceiling $H$. The preceding
error analysis, before using $A\le\OPT$, bounds this class's rounding
and placement errors by $O(H\sqrt{1+A_H/H})$ after rescaling.
The used ceilings sum to at most $4h_{\max}$. Cauchy--Schwarz gives
\[
 \sum_H H\sqrt{1+A_H/H}
 \le\sqrt{\left(\sum_H H\right)\left(A+\sum_H H\right)}
 =O\!\left(\sqrt{h_{\max}\OPT}\right).
\]
\end{proof}

\begin{corollary}\label{cor:finite-durations}
For at most $k$ distinct durations, one deterministic online algorithm
satisfies $\ALG\le(3/2)\OPT+kh_{\max}$, without knowing the durations
or $k$ in advance.
\end{corollary}
\begin{proof}
Use the cell options for each exact duration $w\le1/3$ and the two
endpoint options with $u=w$ for each exact duration $w>1/3$. Keep a
separate set of counters for every distinct duration; no phases, tiny
shelves, or rounding are needed. There are at most $k$ sets, each
costing at most $h_{\max}$. Charged durations now equal actual
durations, so the coloring comparison gives target load at most
$(3/2)\OPT$.
\end{proof}

\paragraph{Implementation.}
Phase thresholds are multiplied by four. A grid is refined by taking
the geometric mean of each consecutive pair of its endpoints; old
endpoints and their counters are retained. The mathematical algorithm
uses exact real endpoints. Equivalently, class comparisons can be made
by raising positive durations to integer powers and comparing with
rational numbers, so irrational starting times do not affect its
specification. Through $n$ arrivals there are $O(\sqrt{n+1})$ endpoint
classes. Binary search locates the next rounded endpoint, after which
its assignment uses two counters. The fixed cell classes use a constant
number of counters per job. For tiny jobs, retain one open shelf record
per nonempty demand class and block. This description uses only the
job information revealed so far.

\subsection{An algorithm using randomized profiles for bounded demands}
\label{sec:randomized-profiles}

\begin{theorem}\label{thm:research-anchor}
There is a randomized online algorithm for demand strip packing such that,
for every fixed finite input with $0<w_j\le1$ and $0<h_j\le1$,
\[
 \mathbb E\ALG
 \le 1.469308\OPT
       +2\sqrt{802\OPT}+\frac{3243177}{26065}.
\]
Consequently, for every $\epsilon>0$, the same algorithm satisfies
\[
 \mathbb E\ALG
 \le (1.469308+\epsilon)\OPT
       +\frac{3243177}{26065}+\frac{802}{\epsilon}.
\]
The randomness consists of independent samples from finitely many fixed
rational distributions.
\end{theorem}

The algorithm uses two placement rules: independent random placements
for jobs longer than $1/401$, and deterministic shelves for shorter jobs.
Its 48 tabulated probability vectors are extended to the remaining
duration classes by one formula on equal subdivisions of the horizon.
For a duration $w$ assigned
randomly, its placement profile $f_w(t)$ is the probability that its
interval covers time $t$. Lemma~\ref{lem:anchor-certificate}
reduces the analysis to finitely many inequalities over these profiles.
The complete rational data and exact verifier are in the computational
supplement~\cite{dsp-computations}; Appendix~\ref{sec:literal-certificate}
describes the data and the checks.

\subsubsection{The algorithm}

Set $Q=400$, $B=16$, $c=21/20$, and $\gamma=1/(Q+1)=1/401$.
The horizon has $B$ consecutive density blocks
$B_b=[b/B,(b+1)/B)$, indexed by $b=0,\ldots,B-1$.
A density charge $\kappa_b$ is a fixed nonnegative coefficient used to
bound load by area in block $b$. Choose symmetric density charges whose
first eight numerators, over denominator $10^6$, are
\[
 (1131190,1131190,1131190,1131190,
   1131326,1251413,1072640,419861).
\]
The remaining entries are their reflection. Their sum is $Bc$.
For $q=2,\ldots,Q$, duration category $q$ consists of the jobs with
$1/(q+1)<w\le1/q$. Its placement probabilities are denoted
by $\pi_{q,0},\ldots,\pi_{q,q-1}$. These are nonnegative, sum to one,
and satisfy $\pi_{q,a}=\pi_{q,q-1-a}$.

\paragraph{Completing the probability distributions.}
Put $K=49$.  The probabilities for $2\le q\le K$ are the rational
vectors tabulated in the computational supplement~\cite{dsp-computations}.
Appendix~\ref{sec:literal-certificate} specifies their representation.
For $K<q\le Q$,
put $C_{q,a}=[a/q,(a+1)/q)$ and define
\[
 \begin{gathered}
 m_{q,a}=\min\{\kappa_b:\operatorname{length}(B_b\cap C_{q,a})>0\},\\
 M_q=\sum_{a=0}^{q-1}m_{q,a},\qquad \pi_{q,a}=m_{q,a}/M_q.
 \end{gathered}
\]
These are explicit rational probabilities, and symmetry of the density
charges makes the probability vectors symmetric.

\paragraph{Jobs longer than $\gamma$.}
If $w>1/2$, independently choose start $0$ or $1-w$, each with probability
$1/2$.  Otherwise, find the unique integer $q\in\{2,\ldots,Q\}$ for which
$1/(q+1)<w\le1/q$.  Independently sample $a$ according to $\pi_{q,a}$,
put $\alpha=a/(q-1)$, and choose start
\[
 s=\alpha(1-w).
\]
The chosen interval is
\begin{equation}\label{eq:anchor-interval}
 [\alpha(1-w),\ \alpha+(1-\alpha)w).
\end{equation}
In particular, this algorithm uses the actual duration $w$ without upward
rounding.  It makes one independent random choice for each such job.

\paragraph{Jobs of duration at most $\gamma$.}
Use the same $B$ density blocks, each of length $1/B$.
Define the target proportions
\[
 \rho_b=\frac{\kappa_b}{Bc},\qquad
 \eta=\frac1{c(1-B\gamma)}\in(0,1).
\]
Maintain $A_b$, the total area of tiny jobs already assigned to block $b$.
Assign the next tiny job to a block minimizing $A_b/\rho_b$, ignoring blocks
with $\rho_b=0$, breaking ties by block index. Increase that counter by $wh$.

Within each block, run Next Fit separately for the demand classes
$(\eta^{k+1},\eta^k]$, $k=0,1,\ldots$.  A shelf of class $k$ has width $1/B$
and height $\eta^k$.  Jobs are placed consecutively from left to right on
its current open shelf.  If the next job would not fit, close that shelf
and start another shelf of the same class. Its start time is its
horizontal coordinate within its assigned block.  Shelves need not be physically
placed in the strip: they are a way to define starts and upper-bound load.

\subsubsection{The tiny-job load}

\begin{lemma}\label{lem:anchor-tiny}
Let $A_{\rm tiny}$ be the total area of tiny jobs.  At every point in block
$b$, the tiny-job load is at most
\[
 \kappa_b A_{\rm tiny}+C_{\rm tiny},\qquad
 C_{\rm tiny}=Bc\gamma+\frac1{1-\eta}.
\]
For the concrete parameters, $\eta=1604/1617$ and
$C_{\rm tiny}=3243177/26065$.
\end{lemma}
\begin{proof}
Before an assignment, at least one nonzero-proportion block has
$A_b/\rho_b\le\sum_b A_b$.  A tiny job has area at most $\gamma$, since
its demand is at most one.  Looking at the last assignment to each block
therefore gives
$A_b\le\rho_b A_{\rm tiny}+\gamma$.

If a shelf of height $H=\eta^k$ is closed, the total area on it is greater
than $\eta H(1/B-\gamma)$.  Thus the sum of all closed-shelf heights in
block $b$ is at most
\[
 \frac{A_b}{\eta(1/B-\gamma)}=Bc A_b.
\]
The open shelves have total height at most
$\sum_{k\ge0}\eta^k=1/(1-\eta)$.  Summing shelf heights bounds the load
everywhere in the block and gives the claim.  Substitution yields
$Bc\gamma=84/2005$ and $1/(1-\eta)=1617/13$.
\end{proof}

\subsubsection{A finite criterion for all real-duration patterns}

Write $\kappa(t)=\kappa_b$ on block $b$.

\begin{lemma}\label{lem:anchor-extension}
For the listed density charges and $50\le q\le Q$, the profiles satisfy
\[
 f_w(t)\le\left(\kappa(t)+\frac9{500000}\right)w
 \qquad\bigl(1/(q+1)<w\le1/q\bigr).
\]
For $q\ge51$, the stronger bound $f_w(t)\le\kappa(t)w$ holds.
\end{lemma}
\begin{proof}
The \emph{total variation} of the piecewise constant density is the
sum of the absolute differences between consecutive density charges:
\[
 V_\kappa=\sum_{b=0}^{B-2}|\kappa_{b+1}-\kappa_b|
         =\frac{38071}{20000}.
\]
Within a cell $C_{q,a}$, the difference between the density and its
minimum is at most the sum of jumps strictly inside that cell.
The cell has length $1/q$. Integration and summation give
\[
 M_q\ge q\int_0^1\kappa(t)\,dt-V_\kappa
       =\frac{21q}{20}-V_\kappa\ge q+1
       \qquad(q\ge59).
\]
For the remaining categories, direct summation of the listed charges gives
\[
 \min_{51\le q\le58}(M_q-q-1)=\frac{32741}{125000}>0,
 \qquad M_{50}=\frac{12749819}{250000}.
\]
An interval of anchor $a$ and duration at most $1/q$ lies in its cell
$C_{q,a}$, and the anchor intervals are disjoint. At a covered point
in block $b$, its probability is therefore at most $\kappa_b/M_q$.
For $q\ge51$, this is at most $\kappa_b/(q+1)<\kappa_b w$.
For $q=50$, it is less than $51\kappa_b w/M_{50}$, and
\[
 \left(\frac{51}{M_{50}}-1\right)\max_b\kappa_b
 =\frac{181}{12749819}\cdot\frac{1251413}{10^6}
 <\frac9{500000}.
\]
This proves both bounds. Positive-length intersections give the
correct value also at cell and block boundaries, because both
partitions are half-open.
\end{proof}

The finite criterion below applies to any integer $K\ge2$, any even
number $B$ of density blocks, and symmetric probabilities and density
charges of the form above. Here $K=49$ and $B=16$.
For these data, $f_w(t)$ is the coverage probability under the same
random placement rule for $w>1/(K+1)$.
For a proposed coefficient $R\ge0$, the required profile inequality is
\begin{equation}\label{eq:anchor-pattern}
 \sum_{i=1}^m f_{w_i}(t)+\kappa(t)v\le R
 \quad\text{whenever}\quad
 w_i>1/(K+1),\quad v\ge0,\quad \sum_i w_i+v\le1.
\end{equation}
The scalar $v$ represents the total duration of jobs of duration at most $1/(K+1)$ in one
nonoverlapping pattern.  It is not assumed to be the size of one job.

For category $q$, the possible intervals in \eqref{eq:anchor-interval}
are disjoint because the gap between consecutive intervals is
$(1-qw)/(q-1)\ge0$.  As $w$ increases, each interval expands.  At $w=1/q$
the $q$ intervals form the partition into cells
$[a/q,(a+1)/q)$.  Consequently, at a point $t$ in the interior of this
cell, only anchor $a$ can cover $t$.

Call a job active at $t$ if its profile $f_w(t)$ is positive.
It is enough first to treat $0<t<1/2$. For each $q$, let
$a_q=\lfloor qt\rfloor$ and $\alpha_q=a_q/(q-1)$.  An active job in this
category contributes exactly $\pi_{q,a_q}$.  Its duration is at least
\begin{equation}\label{eq:anchor-cost}
 d_q(t)=
 \begin{cases}
  \max\{1/(q+1),\,1-t/\alpha_q\},&t<\alpha_q,\\
  \max\{1/(q+1),\,(t-\alpha_q)/(1-\alpha_q)\},&t\ge\alpha_q.
 \end{cases}
\end{equation}
The first branch is used only when $\alpha_q>0$, and the second only when
$\alpha_q<1$.  The lower bound $1/(q+1)$ is strict.  The second branch is
also strict, since an interval excludes its right endpoint.  The first
branch is weak, since an interval includes its left endpoint.

There is at most one job of duration greater than $1/2$.  Its contribution
is either absent, $1/2$, or $1$.  Upper bounds for these three cases are
obtained from the following residual capacities and fixed contributions:
\[
 (u(t),p)= (1,0),\quad (1/2,1/2),\quad (t,1).
\]
Indeed, a wide job always contributes at least $1/2$ at $t<1/2$; it
contributes $1$ only if its duration is at least $1-t$.  In the middle
case its actual duration is strictly greater than $1/2$.

\paragraph{The structural partition.}
Partition $[0,1/2]$ at every point in that interval of the following forms:
\[
 0,\quad\frac12,\quad\frac bB,\quad\frac aq,\quad
 \alpha,\quad\frac{q\alpha}{q+1},\quad
 \alpha+\frac{1-\alpha}{q+1},
\]
where $2\le q\le K$, $0\le a<q$,
$\alpha=a/(q-1)$, and $0\le b\le B$.
Repeated points are merged. Inside any resulting open region $(x,y)$,
the density block, the active anchor $a_q$, and the active branch of every
$d_q$ are fixed; each $d_q$ is affine there.  Use these affine formulas
also at $x$ and $y$.  In particular, both one-sided configurations at a
partition point are considered separately.

\begin{lemma}[Finite certificate]\label{lem:anchor-certificate}
Suppose the following finite family of inequalities holds.  For every
structural region, each of its two endpoints $z$, each of the three pairs
$(u,p)$ above, and all nonnegative integer vectors $(n_q)_{q=2}^K$ with
\begin{equation}\label{eq:anchor-strict-cap}
 \sum_{q=2}^K n_qd_q(z)<u(z),
\end{equation}
require
\begin{equation}\label{eq:anchor-finite-ineq}
 p+\sum_{q=2}^K n_q\pi_{q,a_q}
   +\kappa_b\left(u(z)-\sum_{q=2}^K n_qd_q(z)\right)\le R.
\end{equation}
Then the all-real-duration inequality \eqref{eq:anchor-pattern} holds at
every point $t\in[0,1)$.
\end{lemma}

\begin{proof}
First fix $t$ in the interior of a structural region.  Omit every job of duration greater than $1/(K+1)$ whose profile is zero at $t$.  This cannot increase total
duration, and the unused capacity may be charged at the nonnegative
rate $\kappa_b$.  Select the appropriate wide-job case $(u,p)$, and let
$n_q$ count the remaining jobs in category $q$.  Put
\[
 r(x)=u(x)-\sum_q n_qd_q(x).
\]
The actual durations give $r(t)\ge v\ge0$, and the left side of
\eqref{eq:anchor-pattern} is at most
\[
 p+\sum_q n_q\pi_{q,a_q}+\kappa_b r(t).
\]
The function $r$ is affine on the closed region.  If $r(t)>0$, an endpoint
$z$ maximizing $r$ has $r(z)\ge r(t)>0$, so
\eqref{eq:anchor-finite-ineq} gives the required bound.

Suppose instead that $r(t)=0$.  Then every active job's duration must
equal its lower bound $d_q(t)$; the middle wide-job case is impossible.
No active category can be limited by its strict lower class boundary,
or by a strict right-end condition.  Every active category must therefore
use the first branch in \eqref{eq:anchor-cost}, above its class lower
bound.  Its cost has strictly negative slope $-1/\alpha_q$.  In the
absence of a wide job, the residual has strictly positive slope whenever
any category is present; if no category is present, the residual is one
and could not have been zero.  With the high-contribution wide job,
$u(x)=x$, so the residual again has strictly positive slope, even if no
category is present.  Thus the right endpoint $y$ satisfies $r(y)>0$
and its objective dominates the value at $t$.  Its strict-capacity
certificate applies.

This proves the assertion inside every structural region in the left
half of the horizon.  For any fixed finite pattern, the ideal load is a
finite right-continuous step function.  The probabilities and density
charges are symmetric, so away from the finitely many interval endpoints
its value at $t$ equals its value at $1-t$.  The preceding bound therefore
also holds at generic points in the right half.  Approaching every
remaining point from the right, within a constant step, proves the bound
there as well.  The right endpoint $1$ is outside the horizon.
\end{proof}

\subsubsection{Exact verification of the certificate}

The number of integer vectors in Lemma~\ref{lem:anchor-certificate} is
finite: each item has cost at least $1/(K+1)$ and each capacity is at most
one.  An exhaustive rational enumeration would therefore be a valid
verifier.  The verifier in the computational supplement performs the same enumeration
with safe pruning: it discards a partial choice only after proving that
no extension can violate the inequality. This is branch-and-bound.  The following description also specifies the
inequalities independently of the floating-point optimization that found
the candidate.

For one endpoint and one wide-job case, let $M$ be the least common
multiple of the denominators of the rational costs and the capacity.
Let $D$ be a common denominator of the probabilities and density charges
($D=10^6$ for the present data). Category $q$ has integer cost
and profit
\[
 c_q=Md_q,\qquad p_q=DM(\pi_{q,a_q}-\kappa_b d_q).
\]
An \emph{unbounded integer knapsack problem} chooses nonnegative integer
item multiplicities, maximizing total profit subject to a bound on total
cost. Here the strict capacity is $Mu-1$, and
\eqref{eq:anchor-finite-ineq} holds exactly when no such choice has profit
greater than
\[
 \left\lfloor (R-p-\kappa_bu)DM\right\rfloor.
\]
Items of nonpositive profit may be omitted.  For the remaining items,
the verifier branches on every possible integer multiplicity, in
nonincreasing profit-per-cost order.  A node is pruned only if its current
profit plus the best remaining fractional profit bound is at most the
threshold, or an earlier node at the same item index and remaining
capacity had at least as much profit.

All comparisons, upper bounds, and capacity calculations in this stage
use integers. No floating-point arithmetic is used by the verifier.
For $K=49$ and $R=146929/100000$, the tabulated certificate passes all
8,519 nonzero-capacity checks. Thus Lemma~\ref{lem:anchor-certificate}
proves \eqref{eq:anchor-pattern} with $R=146929/100000$ for arbitrary
real durations.

\subsubsection{Expected deviation of independent intervals}
\label{subsec:gaussian-interval-deviation}

We compare fixed signed interval loads with a Gaussian walk on their
endpoints.  A \emph{standard normal variable} has density
$(2\pi)^{-1/2}e^{-x^2/2}$ on the real line.  A \emph{centered Gaussian
vector} is a linear transformation of a vector of independent standard
normal variables; all its coordinate means are zero, and singular
covariance matrices are allowed.  A \emph{uniform sign} is a random
variable taking the values $-1$ and $1$, each with probability $1/2$.
The Gaussian variables are used in the analysis.  We give the comparison
argument in full.

\begin{lemma}[Finite Gaussian comparison]\label{lem:finite-gaussian-comparison}
Let $(X_i)_{i=0}^m$ and $(Y_i)_{i=0}^m$ be centered Gaussian vectors.  If
\[
 \mathbb E(X_i-X_j)^2\le\mathbb E(Y_i-Y_j)^2
 \qquad(0\le i,j\le m),
\]
then $\mathbb E\max_iX_i\le\mathbb E\max_iY_i$.
The two vectors need not have equal coordinate variances.
\end{lemma}
\begin{proof}
Take independent copies of the two vectors, without changing their individual
laws.  For $\lambda>0$, set
\[
 F_\lambda(z)=\frac1\lambda\ln\sum_{i=0}^m e^{\lambda z_i},
 \qquad p_i(z)=\frac{e^{\lambda z_i}}{\sum_j e^{\lambda z_j}}.
\]
An indicator $\mathbf1_{\{\text{condition}\}}$ is one when its
condition holds and zero otherwise. The first derivatives of $F_\lambda$
are $p_i$, and its second derivatives are
$\lambda(p_i\mathbf1_{\{i=j\}}-p_ip_j)$.
Put $Z(\theta)=\sqrt\theta X+\sqrt{1-\theta}Y$ for $0<\theta<1$.
Gaussian integration by parts and the displayed second derivatives give
\begin{align*}
 \frac{d}{d\theta}\mathbb E F_\lambda(Z(\theta))
 &=\frac\lambda4\sum_{i,j}\mathbb E[p_i(Z(\theta))p_j(Z(\theta))]\\
 &\qquad\cdot
       \bigl(\mathbb E(X_i-X_j)^2-\mathbb E(Y_i-Y_j)^2\bigr)
 \le0.
\end{align*}
For clarity, the integration-by-parts identity used here is
$\mathbb E[G_i f(G)]=\sum_j\mathbb E[G_iG_j]\mathbb E\partial_jf(G)$
for a centered Gaussian vector $G$.  For independent standard Gaussian
coordinates it follows by integrating the normal density and using its
derivative $-x$ times that density; applying a linear transformation proves
the stated identity, including singular covariance matrices.
Differentiation above is valid on every closed subinterval of $(0,1)$;
continuity supplies the endpoints.  The derivatives of $F_\lambda$ are bounded,
so Gaussian integrability justifies these operations.

Integrating the nonpositive derivative gives
$\mathbb E F_\lambda(X)\le\mathbb E F_\lambda(Y)$.
Finally,
\[
 \max_i z_i\le F_\lambda(z)
 \le\max_i z_i+\frac{\ln(m+1)}\lambda.
\]
Letting $\lambda$ tend to infinity proves the lemma.
\end{proof}

\begin{lemma}[Fixed signed intervals]\label{lem:fixed-signed-intervals}
Let $I_j=[s_j,e_j)$ be fixed intervals, let $h_j\ge0$, and let
$\varepsilon_j$ be independent uniform signs.  Put $V=\sum_jh_j^2$.
Then
\[
 \mathbb E_\varepsilon\sup_t
       \sum_j\varepsilon_jh_j\mathbf1_{I_j}(t)
 \le\sqrt{2V}.
\]
The supremum includes a point outside all intervals.
\end{lemma}
\begin{proof}
The case $V=0$ is immediate.  Let $G_j$ be independent standard Gaussian
variables.  Their signs are independent uniform signs, independent of their
absolute values, with $\mathbb E|G_j|=\sqrt{2/\pi}$.
The function
\[
 \Psi(x)=\sup_t\sum_jh_jx_j\mathbf1_{I_j}(t)
\]
is convex and positively homogeneous: $\Psi(ax)=a\Psi(x)$ for every $a\ge0$.  Conditioning on the signs of $G_j$
and applying Jensen's inequality to their absolute values gives
\[
 \mathbb E_G\Psi(G)
 \ge\mathbb E_\varepsilon\Psi(\sqrt{2/\pi}\,\varepsilon)
 =\sqrt{2/\pi}\,\mathbb E_\varepsilon\Psi(\varepsilon).
\]

List the distinct endpoint coordinates as $x_1<\cdots<x_m$.  Group all
coincident endpoints at the same coordinate, and include an initial state
outside the intervals.  Let $X_i$ be the Gaussian interval load just after
processing the endpoints at $x_i$, with $X_0=0$; half-open intervals mean that
endings are removed and starts are added at that coordinate.  These finitely
many states contain every possible interval load.  Put
\[
 v_i=\sum_{j:s_j=x_i}h_j^2+\sum_{j:e_j=x_i}h_j^2,
 \qquad
 Y_i=\sum_{\ell=1}^i\sqrt{v_\ell}\,Z_\ell,
 \qquad Y_0=0,
\]
where the $Z_\ell$ are independent standard Gaussian variables.  Each interval
has two endpoints, so $\sum_i v_i=2V$.
For $i<k$, an interval contributes $h_j^2$ to
$\mathbb E(X_k-X_i)^2$ exactly when one of its endpoints is crossed between
these states.  Crossing both endpoints contributes zero.  The walk variance
counts $h_j^2$ for every crossed endpoint, and hence
\[
 \mathbb E(X_k-X_i)^2\le\sum_{\ell=i+1}^k v_\ell
 =\mathbb E(Y_k-Y_i)^2.
\]
Lemma~\ref{lem:finite-gaussian-comparison} gives
$\mathbb E\max_iX_i\le\mathbb E\max_iY_i$.

For completeness, independent symmetric increments satisfy
\[
 \Pr\{\max_iY_i\ge u\}\le2\Pr\{Y_m\ge u\}
 \qquad(u>0).
\]
Indeed, conditional on the first crossing of $u$, the remaining independent
symmetric sum is nonnegative with probability at least one half.  Integrating
this inequality and using symmetry yields
\[
 \mathbb E\max_iY_i\le2\mathbb E(Y_m)_+=\mathbb E|Y_m|
 =2\sqrt{V/\pi},
\]
since $Y_m$ is normal with variance $2V$.  Combining the two comparisons gives
\[
 \mathbb E_\varepsilon\Psi(\varepsilon)
 \le\sqrt{\pi/2}\,\mathbb E_G\Psi(G)
 \le\sqrt{\pi/2}\,2\sqrt{V/\pi}=\sqrt{2V}.
\]
\end{proof}

\begin{theorem}[One-sided interval deviation]
\label{thm:sharper-interval-deviation}
Let $I_1,\ldots,I_n$ be independent random half-open intervals in a common
bounded horizon, and let $h_1,\ldots,h_n\ge0$ be fixed.  Define
\[
 X(t)=\sum_jh_j\mathbf1_{I_j}(t),\qquad
 \mu(t)=\mathbb E X(t),\qquad V=\sum_jh_j^2.
\]
Then
\[
 \mathbb E\sup_t(X(t)-\mu(t))\le2\sqrt{2V}.
\]
\end{theorem}
\begin{proof}
Let $I_j'$ be independent copies and let $\varepsilon_j$ be independent
uniform signs.  Conditional Jensen's inequality, symmetry of each
original--copy pair, and subadditivity of the supremum give
\begin{align*}
 \mathbb E\sup_t(X(t)-\mu(t))
 &\le\mathbb E\sup_t\sum_jh_j
       \bigl(\mathbf1_{I_j}(t)-\mathbf1_{I_j'}(t)\bigr)\\
 &=\mathbb E\sup_t\sum_j\varepsilon_jh_j
       \bigl(\mathbf1_{I_j}(t)-\mathbf1_{I_j'}(t)\bigr)\\
 &\le2\mathbb E_{I,\varepsilon}\sup_t
       \sum_j\varepsilon_jh_j\mathbf1_{I_j}(t)
 \le2\sqrt{2V}.
\end{align*}
The last step is Lemma~\ref{lem:fixed-signed-intervals}, conditional on the
intervals.  Supremum measurability causes no difficulty: these half-open
interval sums, and their expectations, are right-continuous, so the supremum
may equivalently be taken over a fixed countable dense set together with a
point outside the horizon.
\end{proof}

\subsubsection{From the ideal profiles to expected peak load}

\begin{lemma}\label{lem:anchor-transfer}
If \eqref{eq:anchor-pattern} holds with constant $R$, the algorithm above
satisfies
\[
 \mathbb E\ALG\le\left(R+\frac9{500000}\right)\OPT+C_{\rm tiny}
                       +2\sqrt{2(Q+1)\OPT}.
\]
\end{lemma}
\begin{proof}
Take an optimal schedule and apply the weighted
interval coloring of Lemma~\ref{lem:coloring}.  At every color, the jobs using it have disjoint
intervals and hence total duration at most one.  For each color, apply
\eqref{eq:anchor-pattern} to its jobs of duration greater than $1/(K+1)$;
the scalar $v$ includes all its other jobs. For jobs whose categories
satisfy $K<q\le Q$, Lemma~\ref{lem:anchor-extension} bounds their mean
profiles by their contributions to $\kappa(t)v$, plus $9/500000$
times their total duration. This total duration is at most one in
each color. Integrating over colors gives
\[
 \mu(t)+\kappa(t)A_{\rm tiny}\le\left(R+\frac9{500000}\right)\OPT,
 \qquad
 \mu(t)=\sum_{j:w_j>\gamma}h_jf_{w_j}(t).
\]
Let $X(t)$ be the realized load of the independently randomized jobs.
Theorem~\ref{thm:sharper-interval-deviation} gives
\begin{equation}\label{eq:anchor-deviation}
 \mathbb E\sup_t(X(t)-\mu(t))\le2\sqrt{2\sum_jh_j^2}.
\end{equation}

Every randomized job has $w_j>\gamma$ and $h_j\le1$.  Thus
\[
 \sum_{j:w_j>\gamma}h_j^2
 \le\sum_{j:w_j>\gamma}h_j
 \le\frac{\sum_jw_jh_j}{\gamma}
 \le(Q+1)\OPT.
\]
Lemma~\ref{lem:anchor-tiny}, the ideal inequality, and
\eqref{eq:anchor-deviation} now prove the claim.
\end{proof}

Applying Lemma~\ref{lem:anchor-transfer} with the verified certificate
and $146929/100000+9/500000=1.469308$ proves the first assertion of
Theorem~\ref{thm:research-anchor}.
For its second assertion, use
$2\sqrt{802\OPT}\le\epsilon\OPT+802/\epsilon$.

\paragraph{Online implementation and running time.}
Here $Q=400$ and all distributions are fixed constants.  A non-tiny job
needs a constant number of comparisons and arithmetic operations to find
its category and compute its start.  The tabulated distributions have denominator $10^6$.
For an extension profile, multiply the $m_{q,a}$ by $10^6$; the resulting
integer numerators sum to an integer $N_q$.  Its probabilities therefore
have common denominator $N_q$.  All these numbers are fixed constants
because $Q$ is fixed.  A uniform integer below a fixed denominator $N$ can be
sampled with $\lceil\log_2N\rceil$ fair bits and rejection; the expected
number of trials is less than two.  The cumulative probability table
then locates the chosen anchor.  This takes a constant expected number
of random bits and arithmetic operations per job.

For tiny jobs, a constant-size comparison finds the least area counter.
Maintain open shelf records in a balanced search tree indexed by demand
class.  To find the index of demand $h$, cache successive squares
$\eta^{2^b}$, and use comparisons and a binary expansion to find the
unique $k$ with $\eta^{k+1}<h\le\eta^k$.  If
$L_h=1+\max_j\lceil\log_2(1/h_j)\rceil$, this takes
$O(\log(2+L_h))$ arithmetic operations, because $\eta$ is fixed.  Each
shelf record lookup and update takes $O(\log(n+1))$ operations.
For $n$ jobs the algorithm therefore uses
\[
 O\bigl(n(\log(n+1)+\log(2+L_h))\bigr)
\]
expected arithmetic and comparison operations, $O(n+\log(2+L_h))$
storage, and $O(n)$ expected fair random bits.  This is a real-arithmetic
bound; no bit-complexity claim is made for arbitrary real input values.

\paragraph{Adversary model.}
The guarantee is for fixed inputs, equivalently an oblivious adversary.
The independent random interval choices are used in the expected
supremum estimate.  A pointwise fractional profile certificate by itself
does not provide an online deterministic rounding procedure with the
same asymptotic factor.

\section{Lower bounds for the asymptotic ratio}
\label{app:dsp-marker-three}

\subsection{Deterministic}
\begin{theorem}\label{thm:dsp-marker-three}
Every deterministic online algorithm for demand strip packing has
asymptotic competitive ratio at least $4/3$, even for unit demands.
\end{theorem}
\begin{proof}
Suppose that an algorithm satisfies $\ALG\le r\OPT+C$ for some
$r<4/3$ and a constant $C$ independent of the input.
Scale the time horizon to $[0,16]$. For arbitrarily large even $N$,
we issue three batches of $N/2$, $N$, and $N$ unit-demand jobs.
Their \emph{nominal widths} are $1$, $2$, and $4$, respectively:
a job of nominal width $w$ has actual duration $wu$, where
$1<u<16/15$ is chosen adaptively for that job.

\paragraph{Adaptive durations.}
For a possible final scale $\theta\in(1,16/15)$, define fifteen
\emph{test points} by
\[
 p_i(\theta)=i\theta,\qquad
 p_{16-i}(\theta)=16-i\theta\quad(1\le i\le7),
 \qquad p_8(\theta)=8.
\]
A \emph{block of width $w$} consists of $w$ consecutive indices
from $1,\ldots,15$; its first and last possible positions are called
the two \emph{outermost blocks}.
We choose the durations and assign one block to each job so that
all its assigned test points lie strictly inside its interval.

Maintain a nonempty open interval of possible final scales. Choose
$u$ in this interval, offer a job of duration $wu$, and observe its
placement. If it starts at $0$ or ends at $16$, restrict
the possible scales to a sufficiently small interval below $u$.
The first or last $w$ test points, respectively, then lie strictly
inside the job.
Otherwise, restrict the possible scales to an interval just above
$u$. To see why this works, include the two boundaries among the
test points temporarily. Consecutive gaps are at most $u$, and the
two gaps adjacent to $8$ are smaller than $u$.
If the job does not already contain $w$ test points strictly,
bracket its endpoints by the test points on their outsides.
At most $w$ gaps then span a distance at least $wu$, so equality
holds throughout. Thus the endpoints are test points $w$ gaps
apart, all on one side of $8$. Increasing the scale moves its initial
test point into the job on the left side, or its final test point
into the job on the right side. Together with the $w-1$ points
between its endpoints, this gives the required block.
Strict containment persists on a small open interval.

At every step, make the new interval so short that its length is
less than one sixteenth of its distance from $u$. Nesting the
intervals preserves all earlier assignments. After the three
batches, choose any remaining scale $\theta$ and write
$p_i=p_i(\theta)$.
Call a job \emph{short} if its duration is less than $w\theta$.
Every job not assigned an outermost block is short.
We also have the following useful property:
\begin{quote}
Any set of jobs of total nominal width at most $15$ whose first
arrival is short has total duration less than its total nominal
width times $\theta$.
\end{quote}
Indeed, after that first arrival the new scale interval lies above
its scale $u$. Its distance from $u$ is a lower bound on this job's
shortfall from $w\theta$. All later scales, including $\theta$,
belong to that interval. The total excess of the later durations
over their nominal widths times $\theta$ is at most fifteen times
the interval's length, which is smaller than the shortfall.

\paragraph{Rows and preliminary bounds.}
A \emph{row} is a set of jobs packed consecutively without overlap.
Packing all jobs into a given number of rows of length at most
$16$ bounds $\OPT$ by that number. We describe a row by the triple
of its job counts from the three batches, in this order.
Every row of nominal width at most $15$ fits within the horizon,
since every duration is less than $16/15$ times its nominal width.
Such rows will be called \emph{ordinary rows}.

All row counts below are specified as multiples of $N$.
Fractional counts cause only a bounded rounding error: split each
row type according to which jobs are short, round its number of
copies down, and put the bounded number of leftover jobs in separate
ordinary rows. There are only finitely many row types in each
packing. After division by $N$, these errors and $C$ contribute
$o(1)$ as $N\to\infty$.

Let $aN$ be the number of first-batch jobs assigned an outermost
block, and let $cN$ be the corresponding number in the third batch.
The first batch fits in $N/30+O(1)$ ordinary rows, each containing
fifteen jobs. Its mean load at $p_1$ and $p_{15}$ is at least
$aN/2$, so
\begin{equation}\label{eq:dsp43-outer}
 a\le \frac r{15}+o(1).
\end{equation}
In particular, for sufficiently large $N$ at most $N/10$ first-batch
jobs are not short. The first two batches fit in $N/6+O(1)$ rows
of type $(3,6,0)$. Every second-batch job assigned an outermost
block covers $p_1$ or $p_{15}$. Their number is consequently at
most $(r/3+o(1))N<N/2$.
We may thus use at least $2N/5$ short first-batch jobs and at least
$N/2$ short second-batch jobs. The third batch supplies at least
$(1-c)N$ short jobs, where $0\le c\le1$.

\paragraph{Testing an earlier load.}
For $1\le j\le3$ and $1\le i\le8$, let $L_j(i)$ be the mean of
the loads at $p_i$ and $p_{16-i}$ after batch $j$, divided by $N$.
For $i=8$ this is just the load at $8$, divided by $N$.
Suppose a prefix can be packed into $SN$ ordinary rows and $TN$
additional rows whose occupied lengths are all strictly less than
$p_i$. Call the latter \emph{residual rows}.
Choose $t<p_i$ larger than all their occupied lengths, and append
$TN$ unit-demand jobs of duration $16-t$.
Each new job covers both $p_i$ and $p_{16-i}$ wherever the algorithm
places it. Offline, one fits after the old jobs in each residual
row. Hence
\begin{equation}\label{eq:dsp43-test}
 L_j(i)\le rS+(r-1)T+o(1)
          \le \frac43 S+\frac13 T+o(1).
\end{equation}
Every such continuation is a possible input to the assumed
competitive algorithm, so the resulting inequalities all hold
for the prefixes under consideration.

The eight bounds we need, together with the weights with which
we will add them, are
\begin{center}
\begin{tabular}{@{}cccr@{}}
\toprule
Batch $j$ & Point index $i$ & Bound on $L_j(i)$, up to $o(1)$ & Weight\\
\midrule
1 & 3 & $2/45$             & 20\\
1 & 5 & $7/200$            & 20\\
1 & 7 & $1/40$             & 20\\
2 & 2 & $2/9$              & 19\\
2 & 6 & $13/90$            & 20\\
3 & 2 & $26/45$            & 1\\
3 & 4 & $11/20+c/40$       & 20\\
3 & 8 & $1/3$              & 10\\
\bottomrule
\end{tabular}
\end{center}
Here are explicit packings proving all eight bounds.

\emph{Stopping after a batch.}
The ordinary packings already given prove the bounds on $L_1(3)$
and $L_2(2)$. All three batches fit in $13N/30$ ordinary rows:
$N/3$ of type $(1,1,3)$, $N/15$ of type $(1,7,0)$, and $N/30$
of type $(3,6,0)$. This proves $L_3(2)\le26/45+o(1)$.

\emph{Points $5$ and $7$ after the first batch.}
Put $N/10$ jobs, including all those that are not short, into
residual rows with $i-1$ jobs each. Put the remaining $2N/5$
short jobs into residual rows with $i$ jobs each.
Their occupied lengths are less than $i\theta=p_i$:
for the former rows, $(i-1)16/15<i$; for the latter, all jobs
are short. The resulting bounds are
\[
 L_1(5)\le\frac13\left(\frac1{40}+\frac2{25}\right)+o(1)
          =\frac7{200}+o(1),\qquad
 L_1(7)\le\frac13\left(\frac1{60}+\frac2{35}\right)+o(1)
          \le\frac1{40}+o(1).
\]

\emph{Point $6$ after the second batch.}
Use only residual rows: $N/10$ of type $(1,2,0)$,
$N/5$ of type $(2,2,0)$, and $2N/15$ of type $(0,3,0)$.
Put all first-batch jobs that are not short in the first group;
its nominal row width is $5$.
The second group uses $2N/5$ short first-batch jobs. Its rows
have nominal width $6$ and a short first arrival, so their
occupied lengths are less than $6\theta$.
The first two groups together have room for $3N/5$ second-batch
jobs, so they can contain all those that are not short.
Use short jobs in the third group.
All residual lengths are therefore less than $6\theta$, and the
$13N/30$ rows give $L_2(6)\le13/90+o(1)$.

\emph{Point $4$ after the third batch.}
The following two packings handle $c=0$ and $c=1$.
Each listed multiplicity is divided by $N$.
\begin{center}
\begin{tabular}{@{}cll@{}}
\toprule
 & Ordinary rows & Residual rows\\
\midrule
$c=0$ & $\frac1{20}(2,6,0)$ &
  $\frac15(2,1,0),\quad\frac14(0,2,0),\quad 1(0,0,1)$\\[3pt]
$c=1$ & $\frac13(1,1,3),\quad\frac1{24}(1,7,0)$ &
  $\frac1{32}(4,0,0),\quad\frac3{16}(0,2,0)$\\
\bottomrule
\end{tabular}
\end{center}
For $c=0$, put all first-batch jobs that are not short in ordinary
rows. Put all second-batch jobs that are not short in ordinary
rows or residual rows of type $(2,1,0)$; these have $N/2$ such
positions altogether. Each residual row then either consists
entirely of short jobs or starts with a short first-batch job.
Its occupied length is less than $4\theta$.
There are $N/20$ ordinary and $29N/20$ residual rows, giving
a bound of $11/20$.

For $c=1$, the ordinary rows accommodate all jobs that are not
short. The residual rows use only $N/8$ short first-batch jobs
and $3N/8$ short second-batch jobs.
There are $3N/8$ ordinary and $7N/32$ residual rows, giving
\[
 \frac43\cdot\frac38+\frac13\cdot\frac7{32}
 =\frac{55}{96}<\frac{23}{40}.
\]
For general $c$, take $1-c$ times the first collection of rows
and $c$ times the second. This places precisely $cN$ third-batch
jobs in ordinary rows and the remaining $(1-c)N$ in short
residual rows. Both endpoint packings accommodate up to $N/10$
first-batch and $N/2$ second-batch jobs that are not short, so
their combination does too. Its bound is at most
$(1-c)11/20+c\,23/40=11/20+c/40$.

\emph{The midpoint after the third batch.}
Use $N/2$ residual rows of type $(1,1,1)$ and $N/2$ of type
$(0,1,1)$. Their nominal widths are $7$ and $6$, so their
occupied lengths are less than $7\cdot16/15<8$.
The $N$ residual rows give $L_3(8)\le1/3+o(1)$.

\paragraph{Adding the bounds.}
Multiply the eight inequalities by their listed weights.
Because $L_j(i)$ averages two reflected points, a test of weight
$20$ gives weight $10$ to each of them; the midpoint is counted
only once. Count each job only at the points in its assigned
block, which gives a lower bound on the weighted sum of loads.
\begin{itemize}
\item For a first-batch job, all eight tests count. Every index
from $2$ to $14$ has total weight $10$, and indices $1$ and $15$
have weight zero.
These jobs contribute $10(1/2-a)$ after division by $N$.
\item For a second-batch job, only tests after batches $2$ and $3$
count. These give every even index total weight $10$.
Every block of two consecutive indices contains an even
index, so second-batch jobs contribute at least $10$.
\item For a third-batch job, only tests after batch $3$ count.
Indices $4$, $8$, and $12$ have weight $10$, and indices $2$ and
$14$ have weight $1/2$.
Every block of four consecutive indices contains one of
$4,8,12$. Each outermost block also contains $2$ or $14$.
Thus third-batch jobs contribute at least $10+c/2$.
\end{itemize}
The weighted right-hand sides sum to $217/9+c/2+o(1)$.
Consequently,
\[
 25-10a+\frac c2\le\frac{217}{9}+\frac c2+o(1),
 \qquad\text{so}\qquad a\ge\frac4{45}-o(1).
\]
Together with \eqref{eq:dsp43-outer}, this implies
$4/45\le r/15+o(1)$, and hence $r\ge4/3$ as $N\to\infty$,
a contradiction. The first batch alone has total duration
greater than $N/2$, so every tested input has $\OPT>N/32$;
the contradiction is therefore asymptotic.
\end{proof}

\subsection{Randomized}
\label{sec:randomized-lower}

The construction in the preceding section chooses later
durations from the algorithm's placements. We now use a fixed finite
family of inputs to obtain a lower bound against an oblivious adversary.
All jobs have unit demand. Each input consists of at most three batches:
an initial batch of very short jobs, optionally followed by a medium
batch and a wide batch. The proof assigns nonnegative weights to the
loads on these inputs and uses the fact that an online algorithm makes
the same decisions on their common prefixes.

\begin{theorem}\label{thm:randomized-lower}
Every randomized online algorithm for demand strip packing has
asymptotic competitive ratio at least
\[
 1.315072694203
\]
against an oblivious adversary. The exact rational certificate below
gives a slightly larger bound.
All demands are one and all durations are rational.
\end{theorem}

\subsubsection{The inputs and their offline schedules}

Fix a positive integer $K$, and temporarily scale the horizon to
$[0,K]$.  Dividing every duration and start by $K$ restores the usual
unit horizon without changing any load.  Use a finite rooted
tree whose nodes are numbered so that every parent precedes its
children.  Each node represents one input prefix, and its children
represent alternative continuations of that prefix.  At node $j$, specify an integer duration
$k_j\in\{1,\ldots,K\}$ and a positive rational batch size $m_j$.
For a positive integer $N$, the batch at this node consists of
$Nm_j$ unit-demand jobs of duration $k_j$.  We will choose $N$ so
that every batch size is integral.  Each root-to-node path is one
possible input; all of its batches arrive consecutively in path
order.  Stopping at an internal node is also a possible input.

For every node $v$, supply a rational offline row packing of the
batches on the root-to-$v$ path.  A row places unit-demand jobs
consecutively within the horizon, with total duration at most $K$;
it contributes load at most one at every point.  Thus an integer
number of such rows gives a schedule with peak at most that number.
A row configuration lists a
nonnegative integer number of jobs of each distinct duration on that
path, with total duration at most $K$.  Assign a nonnegative rational
multiplicity to each listed configuration.  The packing is valid
when its total number of slots of every duration is at least the
sum of the corresponding batch sizes on that path.  Write $U_v$
for the sum of its row multiplicities.

Choose $N$ to be a common multiple of the denominators of every
$m_j$ and every row multiplicity.  The scaled configurations then
give integer numbers of rows, and hence an actual offline schedule
of peak at most $NU_v$.  Unused slots can simply be omitted.
Arbitrarily large multiples of the same $N$ are available.

\subsubsection{A weighted-load certificate}

Partition the scaled horizon into the $K$ cells
$[t,t+1)$, where $t\in\{0,\ldots,K-1\}$.  For every input node $v$
and cell $t$, choose a nonnegative rational weight $\lambda_{v,t}$.
Let $\lambda_v(x)$ be the function equal to $\lambda_{v,t}$ on cell
$[t,t+1)$.  Say that $v$ is a descendant of $j$, written
$j\preceq v$, when the root-to-$v$ path contains $j$; a node is its
own descendant.  Define the descendant weight function
\[
 W_j(x)=\sum_{v:\,j\preceq v}\lambda_v(x)
\]
and the minimum weight collected by a duration-$k_j$ job as
\[
 c_j=
 \min_{s\in\{0,\ldots,K-k_j\}}
 \sum_{t=s}^{s+k_j-1}\sum_{v:\,j\preceq v}\lambda_{v,t}.
\]
Finally, put
\[
 \mathcal L=\sum_jm_jc_j,
 \qquad
 \mathcal U=\sum_vU_v\sum_{t=0}^{K-1}\lambda_{v,t}.
\]
Only certificates with $\mathcal U>0$ will be used.

\begin{lemma}\label{lem:random-lower-real-starts}
For every real feasible start $s\in[0,K-k_j]$,
\[
 \int_s^{s+k_j}W_j(x)\,dx\ge c_j.
\]
\end{lemma}

\begin{proof}
The function $W_j$ is constant on every unit cell.  Since $k_j$ is
an integer, both endpoints of $[s,s+k_j)$ cross cell boundaries
only at integer values of $s$.  Its weight integral is therefore
continuous and affine on each interval between consecutive integer
starts.  Its minimum on $[0,K-k_j]$ is attained at an integer start,
where the integral is exactly the sum defining $c_j$.
\end{proof}

\begin{theorem}\label{thm:random-lower-principle}
Every valid certificate above gives the asymptotic competitive-ratio
lower bound $\mathcal L/\mathcal U$ for randomized online demand
strip packing against an oblivious adversary, and consequently for
deterministic online demand strip packing.
\end{theorem}

\begin{proof}
Fix any admissible scale $N$ and couple the algorithm's random
choices on all inputs by using one common random tape.  This makes
its placements on common prefixes identical.  Let $L_v(x)$ denote
the resulting load at point $x$ on the input ending at node $v$.
For each fixed tape, exchanging finite sums and integrals and then
applying Lemma~\ref{lem:random-lower-real-starts} gives
\[
 \sum_v\int_0^K\lambda_v(x)L_v(x)\,dx
 =\sum_j\ \sum_{\text{jobs in batch }j}
      \int_{s}^{s+k_j}W_j(x)\,dx
 \ge N\mathcal L.
\]
Here $s$ denotes the start assigned to the job in the inner sum.
For every input, its load at each point is at most its peak.  If the
algorithm had expected competitive guarantee
$\mathbb E[\ALG(I)]\le r\OPT(I)+C$ for a fixed additive constant
$C$, the feasible offline schedules would therefore imply
\[
 N\mathcal L
 \le\sum_v\left(\sum_t\lambda_{v,t}\right)
                \mathbb E[\ALG(I_v)]
 \le rN\mathcal U+C\sum_{v,t}\lambda_{v,t}.
\]
Divide by $N\mathcal U$ and let $N$ tend to infinity through the
common multiples chosen above.  This proves
$r\ge\mathcal L/\mathcal U$.

The argument assumes a guarantee on every fixed input in the finite
family.  Thus its contradiction identifies a fixed input with a
large expected peak; it does not select an input after seeing the
algorithm's random tape.  All maxima were bounded pointwise before
expectation was taken.
\end{proof}

\subsubsection{The certificate and its offline packings}

The certificate uses horizon $K=1920$ and a tree with $926$ nodes:
one root, $301$ two-batch prefixes, and $624$ three-batch prefixes.
The root batch has mass $K$ and duration one. Every other node
specifies either a second batch or a wide third batch. The computational supplement~\cite{dsp-computations} contains all
rational batch parameters and cell weights, together with an exact
verifier. The offline packings are justified by the following packing lemma.

\begin{lemma}\label{lem:random-lower-row-packing}
Consider $K$ duration-one jobs, $M$ jobs of integer duration $a$,
and $m$ jobs of integer duration $b>K/2$, where
$1<a<b\le K$ and the counts $M,m$ are positive rationals.
Put
\[
 q=\lfloor K/a\rfloor,\qquad z=\lfloor(K-b)/a\rfloor,
 \qquad
 U=\max\left\{\frac{K+aM+bm}{K},
               \frac{M+(q-z)m}{q},m\right\}.
\]
There is a rational row packing of height $U$ covering these job
counts.  For just the initial jobs and one batch of duration $a$
and count $M$, such a packing has height
$\max\{(K+aM)/K,M/\lfloor K/a\rfloor\}$.
\end{lemma}

\begin{proof}
Reserve $m$ rows for one wide job each; the other $U-m$ rows
contain no wide job. These two kinds of row have room for $z$ and
$q$ medium jobs, respectively. Their total number of medium slots is
\[
 zm+q(U-m)\ge M,
\]
by the definition of $U$. In the fraction $M/(zm+q(U-m))$ of each
kind of row, occupy all medium slots; use no medium slots in the rest.
This rational mixture provides exactly $M$ medium jobs, while retaining
exactly $m$ wide jobs and $U$ rows.

Fill each remaining integer-length gap with duration-one slots.
Their total number is $KU-aM-bm\ge K$, again by the definition of
$U$. Deleting excess slots gives the required packing. For the
two-batch case, use $U$ rows with $q=\lfloor K/a\rfloor$ medium
slots each. The same argument applies because $qU\ge M$ and
$KU-aM\ge K$.
\end{proof}

Each record in the certificate has the form
$(p,k,m,\text{entries})$: the parent index, duration, batch count,
and a list of weights on the left half of the horizon.  An entry
$(t,w)$ assigns weight $w$ to cell $t$; an entry $(a,b,w)$ assigns
it to every cell $a,\ldots,b-1$.  Each weight is also assigned to
the reflected cell $K-1-t$.  Unlisted cells have weight zero.

Every batch count and cell weight is written as an explicit rational
number; no abbreviated formulas are needed in the data.

The verifier constructs row packings with the stated heights, verifies every
row capacity and every required job count, and computes all
$c_j$, $\mathcal L$, and $\mathcal U$ using exact rational
arithmetic.  The calculation of descendant weights proceeds from
leaves to root.  Sliding an integer-length window through those
weights then evaluates every possible integer start.

\begin{proof}[Proof of Theorem~\ref{thm:randomized-lower}]
The exact verifier checks that the records form the tree described
above, with positive rational batch masses, integer durations, and
nonnegative cell weights. It constructs offline packings with the heights in
Lemma~\ref{lem:random-lower-row-packing} and checks all $3099$
listed row configurations, including their capacities, multiplicities,
and coverage of every batch on each input path.

It then adds descendant weights from the leaves to the root and
computes each $c_j$ by sliding a length-$k_j$ window through those
weights. All sums and comparisons use integers or exact fractions.
The resulting sums satisfy
\[
 \mathcal U>0,\qquad
 \frac{1315072694203}{10^{12}}\mathcal U
 <\mathcal L<
 \frac{1315072694204}{10^{12}}\mathcal U.
\]
In particular $\mathcal L/\mathcal U>1.315072694203$.
All batch masses and offline row multiplicities are rational, so
arbitrarily large common denominator multiples $N$ produce finite
inputs and feasible integer row packings.
Theorem~\ref{thm:random-lower-principle} therefore proves the claimed
asymptotic lower bound.
\end{proof}

The data were found by numerical optimization, but their verification
uses no optimizer and makes no floating-point acceptance decision.
The computational supplement contains the exact data and checker.
Appendix~\ref{app:randomized-lower-check} describes the verified conditions.
For $V$ nodes and $K$ cells, verification takes $O(VK)$ rational
operations and stores $O(VK)$ rational values. These are arithmetic
operation bounds, not bounds on the bit cost of the fractions.

\section{Concluding remarks}

The absolute and asymptotic problems retain substantial gaps.
For absolute performance, the deterministic bound remains \(11/3\).
Random shifts and a global reflection give a randomized bound below
\(3.182275\). For asymptotic performance, one deterministic algorithm
handles arbitrary positive demands with leading coefficient exactly
\(3/2\) and error \(O(\sqrt{h_{\max}\OPT})\), without an accuracy
parameter or advance bounds on the input. Its relative error vanishes
as \(\OPT/h_{\max}\) grows. Independent randomized profiles give an
asymptotic ratio $1.469308$ for unequal bounded demands.
The fixed input construction raises the
randomized asymptotic lower bound to \(1.315072694203\ldots\),
leaving a gap to the upper bound \(1.469308\).

The deterministic asymptotic lower bound of \(4/3\) has a complete
self-contained proof using three batches and explicit offline packings.
The randomized bounds use finite certificates whose mathematical
verification criteria are proved here; the computational supplement
provides their exact data and reproducible checks.
Further questions include whether a deterministic asymptotic
ratio below \(3/2\) is possible and whether the additive
remainder at coefficient exactly \(3/2\) can be bounded by a
constant when all demands are at most one.

\section*{AI disclosure}

The results in this paper were obtained with the help of ChatGPT Pro Astra 6.1 and 6.2 starting in October 2026, when the absolute upper bound of 11/3 was found. The presentation was edited by the human authors.

{%\raggedright
\bibliographystyle{plain}
\bibliography{references}
}
%\clearpage
\appendix
\section{Finite data and exact verification}
\label{sec:literal-certificate}

The computational supplement is available in the public GitHub
repository~\cite{dsp-computations}. It contains the rational data,
verification programs, and instructions for reproducing the
calculations. The paper's
definitions and verification criteria determine the mathematical
meaning of those data independently of their file representation.
All acceptance checks use integers or exact rational arithmetic;
no optimization solver or floating-point feasibility decision is needed.
The $4/3$ deterministic lower-bound proof is fully contained in
Section~\ref{app:dsp-marker-three} and does not depend on the archive.

\subsection{The randomized profile construction}

For Section~\ref{sec:randomized-profiles}, the data comprise the 16
density charges and 48 symmetric probability vectors, for
$q=2,\ldots,49$. Their common denominator is $10^6$.
Each vector is represented by its first $\lceil q/2\rceil$
numerators; reflection supplies the remaining entries, counting
the center once when $q$ is odd. The formula preceding
Lemma~\ref{lem:anchor-extension} defines the remaining categories
through $Q=400$.

Verification checks nonnegativity, symmetry, normalization, and every
finite inequality of Lemma~\ref{lem:anchor-certificate}.
These are integer knapsack checks with strict capacity, as derived in
Section~\ref{sec:randomized-profiles}. A search branch is discarded
only by an exact fractional upper bound or a previously visited
state with the same remaining capacity and at least as much profit.
For $R=146929/100000$, the certificate passes 8,519 nonzero-capacity
checks. Lemma~\ref{lem:anchor-extension} accounts for the extension
categories; the additional coefficient $9/500000$ in
Lemma~\ref{lem:anchor-transfer} gives the stated ratio $1.469308$.

\subsection{The randomized asymptotic lower bound}
\label{app:randomized-lower-check}

The certificate of Theorem~\ref{thm:randomized-lower} has 926 input
nodes on a horizon of 1920 cells. Its record format is defined in
Section~\ref{sec:randomized-lower}. Verification checks the rooted
tree, positive batch masses, nonnegative cell weights, and integer
durations. It constructs and checks the 3,099 offline row
configurations, including their capacities, multiplicities, and
coverage of every batch on every input path.

Descendant weights are added from leaves to root. Sliding a window
of the job's integer duration through those weights evaluates every
integer start. Lemma~\ref{lem:random-lower-real-starts} proves that
the same minimum applies to arbitrary real starts. Exact rational
arithmetic gives
\[
 1.315072694203<\mathcal L/\mathcal U<1.315072694204.
\]

\subsection{Independent arithmetic checks}

An independent implementation checks the logarithmic constants by
rational interval bounds, the affine envelopes at their breakpoints,
the nested-grid remainder, and the profile inequalities.
These computations supplement the analytical proofs; the reductions
from online algorithms and adversarial inputs to finite inequalities
are given in the paper.

\section{A general adaptive marker framework}
\label{sec:dsp-marker-framework}

This appendix records a general framework for adaptive lower-bound
constructions. It uses the adaptive size separation and long-job
continuation of Balogh et al.~\cite{balogh} on a common grid of
test points. 

Suppose a deterministic algorithm satisfies $\ALG\le r\OPT+C$,
where $r$ is its competitive coefficient and $C$ is independent of the input.
A batch of mass $m_j$ consists of
$Nm_j$ unit-demand jobs, with $N$ tending to infinity through multiples of
the mass denominators. An offline row is a sequence of jobs that fit
end to end in the horizon. A packing into $NU$ rows bounds $\OPT$ by $NU$.
Throughout, loads and row counts are divided by $N$. The area of the first batch alone grows linearly with $N$, so each tested prefix has unbounded optimum.
An additive constant in $\ALG\le r\OPT+C$ contributes only $C/N$ to the
normalized inequalities.

\subsection{Rows and marker blocks}

\begin{lemma}\label{lem:dsp-marker-slots}
Let the nominal widths $w_0<\cdots<w_h$ be positive integers forming
a \emph{divisibility chain}: each $w_j$ divides $w_{j+1}$.
Rows of nonnegative integer capacities $a_b$ accommodate nonnegative
integer job counts $M_j$ if and
only if, for every $j$, the demand $\sum_{z=j}^h (w_z/w_j)M_z$ is at most
$\sum_b\lfloor a_b/w_j\rfloor$.
\end{lemma}
\begin{proof}
A row initially contains $\lfloor a_b/w_j\rfloor$ slots of width $w_j$. Pack in
nonincreasing order of width, filling from the left in each row. Each previously
packed job of width $w_z$ uses exactly $w_z/w_j$ such slots. Hence whenever a
width-$w_j$ job remains, at least one row has room for it. Counting slots gives
necessity as well. Rational normalized counts follow by common scaling.
\end{proof}

Write $H=K+1$ with $K$ odd. For the construction, scale the horizon to $[0,H]$. Let
$u$ range in $(1,1+1/(8H^2))$. Put $p_0(u)=0$ and $p_H(u)=H$. For
$1\le n<H/2$ put $p_n(u)=nu$ and $p_{H-n}(u)=H-nu$, and put
$p_{H/2}(u)=H/2$. The $K$ interior points are strictly ordered.
Consecutive gaps are at most $u$, and the two gaps adjacent to the midpoint
are strictly shorter than $u$.

\begin{lemma}\label{lem:dsp-marker-scale}
For any finite list of nominal integer widths $w\le H/4$, a deterministic adversary
can issue jobs of durations $wu$ and assign each job a block of $w$ consecutive
interior marker indices. There is a common $\theta$ in the permitted scale interval
such that every assigned marker lies strictly inside its job interval at scale
$\theta$. Every job whose block is neither the first nor the last possible block
has actual duration strictly less than $w\theta$.
\end{lemma}
\begin{proof}
Maintain a nonempty open interval of possible final scales. Choose an interior
scale $u$, offer duration $wu$ and observe the placement. If the job is flush with
the left or right boundary, reduce the scale slightly. The first or last $w$ markers,
respectively, are then strictly inside the job. Restrict the open interval to scales
with this property, all less than $u$.

For a job flush with neither boundary, we can increase the scale slightly and keep
$w$ markers strictly inside it. If it already contains $w$ markers strictly, this
follows by continuity. Otherwise, bracket its two endpoints by the markers on
their outsides, allowing the two physical boundaries for this argument. At most
$w$ successive gaps then span a distance at least $wu$. Equality is forced. The endpoints are themselves markers exactly $w$ indices apart, and all intervening
gaps have length $u$. This entire segment belongs to one side of the midpoint.
On the left, its initial marker moves into the interval when $u$ increases,
and on the right its final marker moves into the interval. The entering marker
is an interior marker because the job is flush with neither boundary. Together
with the $w-1$ markers strictly between the endpoints this gives the block.
Shrink the open interval about the increased scale, keeping its lower end above $u$.
All earlier guarantees are retained by nesting. After finitely many arrivals take
any $\theta$ in the remaining interval. Every job handled by increasing the scale
has duration below $w\theta$. All choices of scale can be made rational, even
when the algorithm uses irrational starting times, since each new admissible
set contains an open interval.
\end{proof}

Let $e_j$ denote the fraction of batch $j$ assigned to one of the two outermost
blocks. We may count every such job among the unrestricted jobs. At least
$Nm_j(1-e_j)$ jobs of type $j$ have duration below $w_j\theta$.
Averaging the loads at the first and last marker after batch $j$ gives
$m_j e_j/2\le r U_j+o(1)$, where $U_j$ is the normalized number of
ordinary rows from Lemma~\ref{lem:dsp-marker-slots} with capacity $K$ for all batches through $j$.
More explicitly, $U_j$ is the maximum over $0\le i\le j$ of
$\bigl(\sum_{z=i}^j(w_z/w_i)m_z\bigr)/\lfloor K/w_i\rfloor$.
Thus in the limit $0\le e_j\le\min\{1,2rU_j/m_j\}$.

\subsection{Offline witnesses for a marker test}\label{sec:dsp-marker-witness}
For a prefix through batch $h$ and $1\le n\le H/2$, test the mean load of the
assigned blocks at marker indices $n$ and $H-n$. A witness specifies $S$ ordinary
rows, $B$ \emph{regular residual rows} of nominal capacity $n-1$, and
$D$ \emph{special residual rows} of nominal capacity $n$. The residual
rows will each receive one final long job. Special rows use only jobs
certified shorter than $w_j\theta$, and $D=0$ at the midpoint.
Let $s_j$ be the mass of type $j$ packed in the $D$ rows. The exact feasibility
conditions are $0\le s_j\le m_j(1-e_j)$ and, for $0\le j\le h$,
\[
\begin{aligned}
 \sum_{z=j}^h (w_z/w_j)s_z &\le D\lfloor n/w_j\rfloor,\\
 \sum_{z=j}^h (w_z/w_j)(m_z-s_z)&\le
 S\lfloor K/w_j\rfloor+B\lfloor(n-1)/w_j\rfloor .
\end{aligned}
\]
Here an unused type may have $s_j=0$ throughout a test. Lemma~\ref{lem:dsp-marker-slots}
produces the two nominal packings. Every ordinary row has actual occupied length
less than $H$. For $n<H/2$, the ordinary residual rows use less than $n\theta$,
and every special residual row uses strictly less than $n\theta$ because all
of its jobs are shorter than their nominal widths times $\theta$. Choose one
residual length $t$ strictly below $n\theta$ and above all these occupied lengths.
At the midpoint choose $t<H/2$ in the same way using only residual capacity $n-1$.
For empty residual rows one can take any sufficiently small positive $t$ when
no other residual length is required. Append jobs of duration $H-t$, one per
residual row. Every new job covers both tested points. The resulting bound on
the mean normalized load of the prefix is
$r(S+B+D)-B-D+o(1)$.

\paragraph{Interpolation and integral inputs.}
A test can cover a box of values of $e$. Give a feasible fractional witness at
each corner, interpolating their row patterns with any nonnegative weights
having the desired barycentre. The job counts, supplies of shorter jobs and
row counts combine linearly. Thus any affine function $a+\sum b_j e_j$ above
the witness costs at all corners bounds the tested load throughout the box.
It suffices to vary those coordinates whose shorter jobs are used.

For precision, take a subsequence on which the normalized counts of every assigned
block converge along the full sequence of batches. There are finitely many such
counts. For their limiting endpoint fractions, take the indicated combination of
rational corner packings. Each has finitely many row patterns. Round the scaled
number of copies of each pattern up to an integer. The number of additional rows
is bounded independently of $N$. A discrepancy of $o(N)$ between limiting and
actual supplies can be handled by deleting surplus entries and giving unmatched
jobs separate rows. In particular only $o(N)$ designated short entries can be
missing. Choose $t$ after the actual jobs have been assigned to residual rows.
The normalized cap follows on passing to the limit. Every test is a possible
continuation of its own prefix, regardless of which later batches are used to
select the case of the proof.

\subsection{Combining the marker inequalities}\label{sec:dsp-marker-charge}
A test $t$ has prefix $h_t$, marker $n_t$, weight $\lambda_t>0$, and cap
$a_t+\sum_j b_{tj}e_j$. For each possible block of type $j$, sum half the weight of each test
with $h_t\ge j$ times the number of its tested markers in the block;
count a repeated midpoint twice. For an outermost block, subtract
$\sum_t\lambda_t b_{tj}/m_j$ as well. Let $E_j$ and $I_j$ be the
minimum resulting coefficients over the outermost and interior blocks,
respectively. If $0\le e_j\le u_j$, the weighted inequalities imply
\begin{equation}\label{eq:dsp-marker-charge}
 \sum_j m_j\min\{I_j,\,u_jE_j+(1-u_j)I_j\}
 \ \le\ \sum_t\lambda_t a_t.
\end{equation}
Indeed, each batch contributes at least its term on the left, since a fraction
$e_j$ of its mass has an outermost block and the expression
$e_jE_j+(1-e_j)I_j$ is affine in $e_j$. A positive left-minus-right difference
contradicts the assumed guarantee.

\end{document}